\documentclass[twocolumn,amsmath,trackchanges]{aastex702}
\graphicspath{{./}{figs/}{n1/}}

\begin{document}

\title{Phase Warping: An Efficient Method for Fitting Pulsation Light and Radial Velocity Curves. Application to Classical Cepheids}

\author[orcid=0000-0003-3861-8124,sname='B. Pilecki']{Bogumi{\l} Pilecki}
\affiliation{Centrum Astronomiczne im. Miko{\l}aja Kopernika, PAN, Bartycka 18, 00-716 Warsaw, Poland}
\email[show]{pilecki@camk.edu.pl}

\author[orcid=0000-0002-6458-5066,sname='J. F. Gonzalez']{Jorge Federico Gonz\'alez}
\affiliation{Instituto de Ciencias Astron\'omicas, de la Tierra y del Espacio (ICATE), CONICET-UNSJ, Av. Benavidez oeste 8175, Chimbas, San Juan, Argentina}
\affiliation{Centrum Astronomiczne im. Miko{\l}aja Kopernika, PAN, Bartycka 18, 00-716 Warsaw, Poland}
\email[show]{jfgonzalez@conicet.gov.ar}


\begin{abstract}
Accurately representing the variability of pulsating stars is challenging when only a limited number of observations is available, as is often the case for infrared photometry, spectroscopy, and space-based observations from facilities such as Gaia, HST, and JWST. Sparse phase coverage can compromise distance determinations based on the Baade--Wesselink method and mean-magnitude estimates used in period--luminosity relations, particularly for extragalactic variables. Existing approaches, including principal component analysis and template fitting, can mitigate these limitations but generally require population-specific calibrations and are not universally applicable. We introduce a simple, general method based on nonlinear phase warping, analogous to the transformation between the true and eccentric anomalies, which enables pulsation curves to be represented by low-order Fourier series. The method reduces the number of parameters by about 50\% while producing smoother representations, particularly for strongly asymmetric light and radial velocity curves. Unlike template-based approaches, it requires no prior analysis of larger stellar samples and can be applied to different classes of pulsating variables across a wide range of periods, while also facilitating the
construction of smooth and compact light and radial velocity curve templates. We demonstrate its performance using photometric and spectroscopic observations of classical Cepheids. The analogy between phase warping and Keplerian orbital motion, with warping strength corresponding to eccentricity, may also offer new insights into stellar pulsation physics.
\end{abstract}

\keywords{Pulsating variable stars (1307), Time series analysis (1916), Light curves (918), Stellar pulsations (1625), Cepheid variable stars (218)}


\section{Introduction}
\label{sec:intro}

Pulsating variable stars are fundamental tools in stellar astrophysics and observational cosmology. In particular, classical Cepheids play a central role in the extragalactic distance scale through their well-established period--luminosity (PL; or Leavitt) relations \citep{Leavitt1912, Freedman2001, Riess_2022_Hubble_1.4}. Accurate characterization of their photometric and radial velocity (RV) variations is essential for determining mean magnitudes and distances, as well as for investigating stellar pulsation and atmospheric dynamics. However, reconstructing the full variability cycle from a limited number of observations remains a significant challenge.

This problem is particularly relevant for observations requiring substantial telescope time or involving limited temporal sampling. Near- and mid-infrared photometry, high-resolution spectroscopy, and observations of distant or faint pulsating stars often provide only a handful of measurements unevenly distributed over the pulsation cycle.
Similar limitations arise in observations obtained with space-based facilities such as the \textit{Hubble Space Telescope} (\textit{HST}), the \textit{James Webb Space Telescope} (\textit{JWST}), and, for some sources and observables, \textit{Gaia}. Sparse phase coverage can introduce systematic errors in mean magnitudes, amplitudes, and RV curve
properties, affecting distance measurements based on PL relations and the Baade--Wesselink technique \citep{Baade1926, Wesselink1946}. It can also hamper the separation of orbital and pulsational motion in binary
pulsating stars \citep{Pilecki_2024_cepgiants2}. These effects are particularly important in extragalactic applications, where obtaining densely sampled light or RV curves is often impractical.

Fourier decomposition has long been a standard tool for representing the periodic variability of pulsating stars \citep[e.g.,][]{SimonLee1981}. Its flexibility allows a wide range of light- and RV-curve morphologies to be reproduced, including the pronounced asymmetries and localized features characteristic of many pulsating variables. However, accurately
describing such features often requires higher-order harmonics, increasing the number of free parameters and the sensitivity to observational noise and phase gaps. With sparse or unevenly sampled data, conventional Fourier fitting can become poorly constrained, producing spurious oscillations or unreliable curve reconstructions.

Alternative approaches include spline-based interpolation and smoothing \citep{Reinsch1967}, Akima interpolation \citep{Akima1970}, and Gaussian process (GP) regression \citep[e.g.,][]{ForemanMackey2017}. While splines provide flexible local representations, their performance depends
on the sampling and smoothing assumptions, particularly across large phase gaps. GPs offer a probabilistic framework with uncertainty estimates, but depend on the adopted covariance kernel and its hyperparameters. Other approaches exploit prior knowledge of pulsation morphology. Template fitting can recover mean magnitudes from very few observations \citep[e.g.,][]{Soszynski2005, Inno2015}, while principal
component analysis (PCA) provides compact representations of characteristic light-curve shapes \citep[e.g.,][]{Kanbur2002}. Although effective, these approaches generally rely on representative training samples or predefined templates, often tailored to specific variable
types, period ranges, or observables. A general, low-dimensional representation of periodic variability therefore remains desirable.

In this Letter, we introduce a simple, efficient method to represent pulsational variability with far fewer free parameters. The approach is based on a nonlinear transformation of the pulsation phase, which enables low-order Fourier series to reproduce complex light and radial velocity curves without requiring templates, training samples, or prior analysis of larger stellar populations. We demonstrate its applicability using different types of observational data for classical Cepheids.

\section{Phase warping}
\label{sec:method}

\begin{figure}
  \centering
  \includegraphics[width=0.96\linewidth]{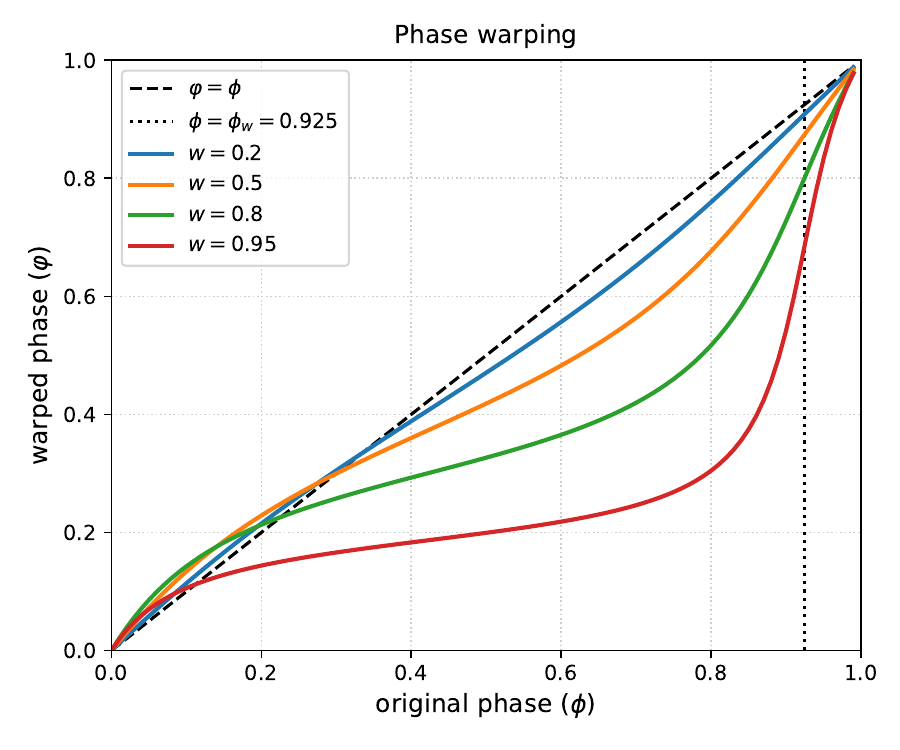}
  \includegraphics[width=0.98\linewidth]{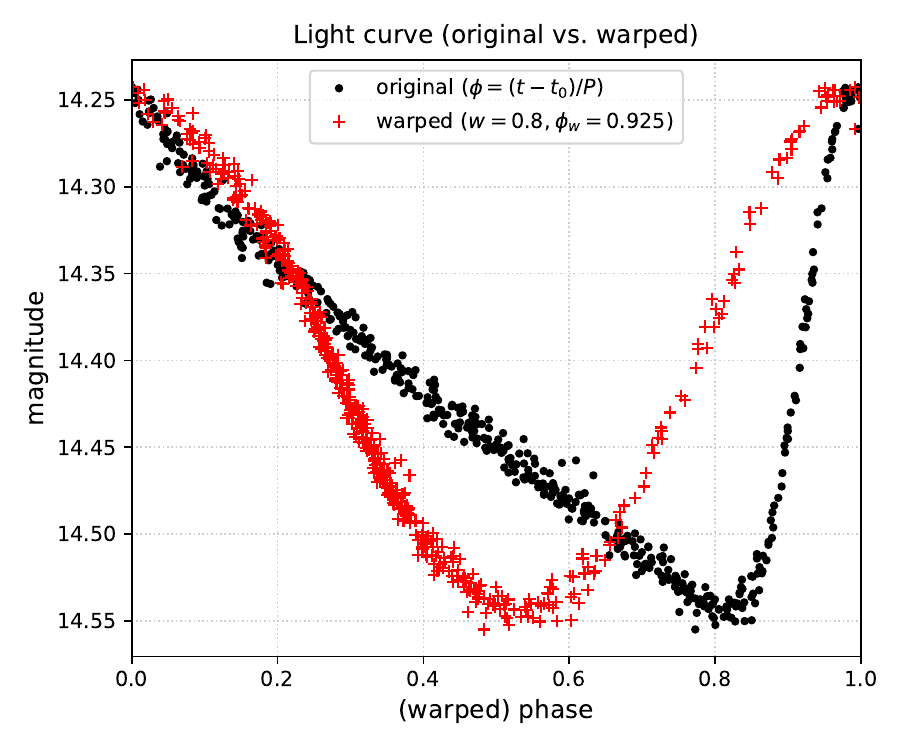}
  \includegraphics[width=\linewidth]{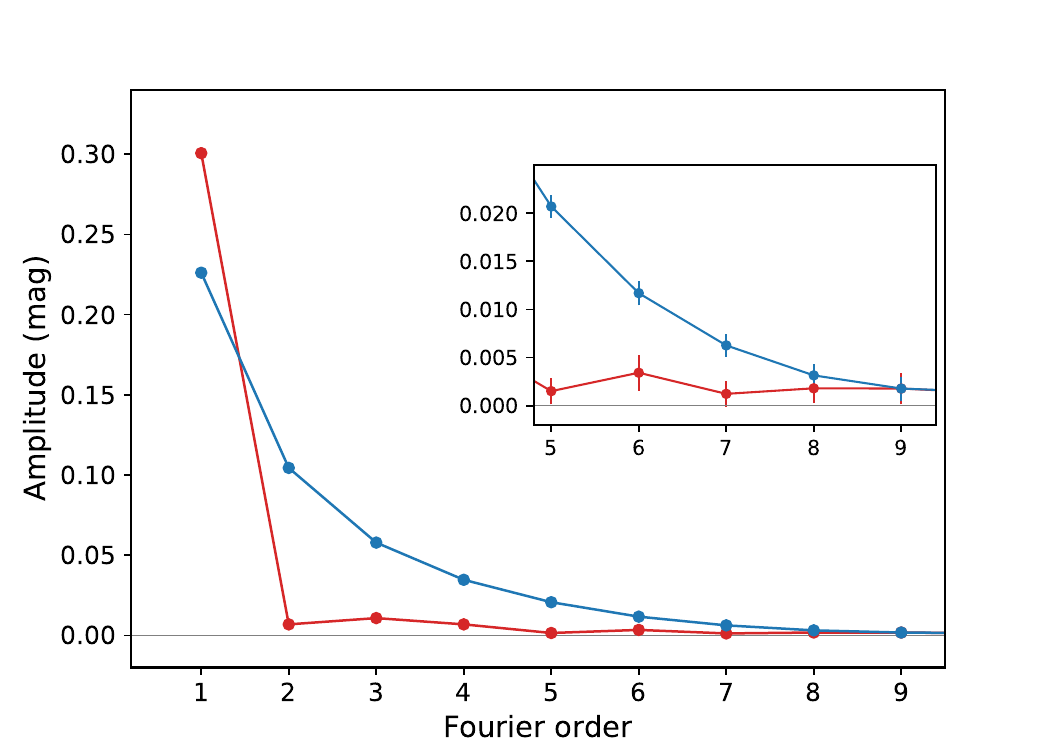}
  \caption{Top: Warped phase as a function of the original phase for several values of the warping strength $w$; larger values of $w$ result in stronger phase distortion. Middle: An example Cepheid light curve in the original and warped phase domains. Bottom: Amplitudes of the $i$th-order Fourier harmonics for a typical fundamental-mode Cepheid light curve with (red) and without (blue) phase warping.} 
  \label{fig:warp_ex}
\end{figure}

The method we propose is based on \emph{phase warping}, a nonlinear transformation of the pulsation phase that simplifies the morphology of variability curves before Fourier decomposition. Rather than increasing the complexity of the fitting function or relying on population-specific templates, we modify the phase coordinate in which the variability is represented. This allows strongly asymmetric curves to be described with significantly fewer Fourier harmonics, while retaining a continuous, periodic, and analytically tractable representation. 

The warped phase ($\varphi$) is calculated from the pulsation phase $\phi$ according to the following transformation:

\begin{equation}
\label{eq:trans}
 \tan (\pi(\varphi - \varphi_0)) = \alpha \tan (\pi(\phi - \phi_w)),
\end{equation}

\noindent where $\alpha$ and $\phi_w$ are free parameters that describe the amplitude and location of the phase warping. We calculate $\varphi_0$ from equation~\ref{eq:trans} so that when $\phi=0$, then $\varphi=0$ as well.
This transformation is analogous to the transformation between the true and eccentric anomalies that describe the Keplerian orbital motion. For ease of interpretation, we represent $\alpha$ as:
$$ \alpha = \sqrt{(1+w)/(1-w)}, $$
\noindent where $w$ is the analog of orbital eccentricity. In this convention, $\phi_w$ marks the point where the warped phase ($\varphi$) increases most steeply, and $w$ is the warping strength. Both parameters vary between 0 and 1, with $\phi_w$ being periodic, so $\varphi(\phi_w=0)=\varphi(\phi_w=1)$.

The upper panel of Fig.~\ref{fig:warp_ex} illustrates phase warping for several values of the warping strength $w$ and a fixed reference warping phase $\phi_w=0.925$. The middle panel shows an example light curve in both the original and warped phase domains. In the warped phase domain, the light curve becomes more sinusoidal and can thus be accurately represented with fewer Fourier harmonics.

When applying phase warping, four approaches can generally be considered.
\begin{enumerate}
\item The simplest approach is to fix the warping parameters at predefined values. Its main advantages are consistency across different datasets and a potential further reduction
in the number of free parameters if the adopted values are close to optimal.
\item The warping parameters can be fitted simultaneously with the Fourier coefficients, allowing a more efficient and general representation of the variability and
potentially maximizing the reduction in the total number of free parameters across a wide range of curve shapes. The drawback is less stable convergence, which can,
however, be mitigated by performing multiple fits with different initial warping parameters (e.g., $w=0.4,0.8$ and $\phi_w=0.2,0.45,0.7,0.95$).
\item An intermediate approach is to first fit a first-order Fourier series simultaneously with the warping parameters, then fix the latter at their best-fit values and increase the Fourier order as required to adequately represent the variability.
\item Alternatively, the warping parameters determined in the first step of approach (3) can be used as initial values for a simultaneous fit of the warping parameters and Fourier coefficients, as in approach (2). This approach appears to offer the best balance between convergence stability and computational efficiency.
\end{enumerate}

In all four approaches, substantially lower-order Fourier series than would otherwise be required can be used. Our tests (see Section~\ref{sec:lcs}) indicate that adopting $n_{\rm warp} \sim n/2 - 1$ is typically sufficient. Phase warping is particularly effective in reducing curve complexity, as illustrated by the small amplitudes of the
higher-order harmonics in the bottom panel of Fig.~\ref{fig:warp_ex}. In typical cases, the transformation renders the curve nearly sinusoidal, almost completely suppressing the amplitudes of the next 4--7 harmonics.
Consequently, a first-order Fourier series is often sufficient to capture the overall shape of the variability. We discuss this in more detail in Appendix~\ref{app:n1}.


\section{Classical Cepheids}

In this section, we demonstrate the performance of the proposed approach using different types of observational data for classical Cepheids, including spectroscopic RV curves and photometric light curves.

\subsection{RV curves}
\label{sec:rvcs}

\begin{figure*}
  \centering
  \includegraphics[width=0.49\linewidth]{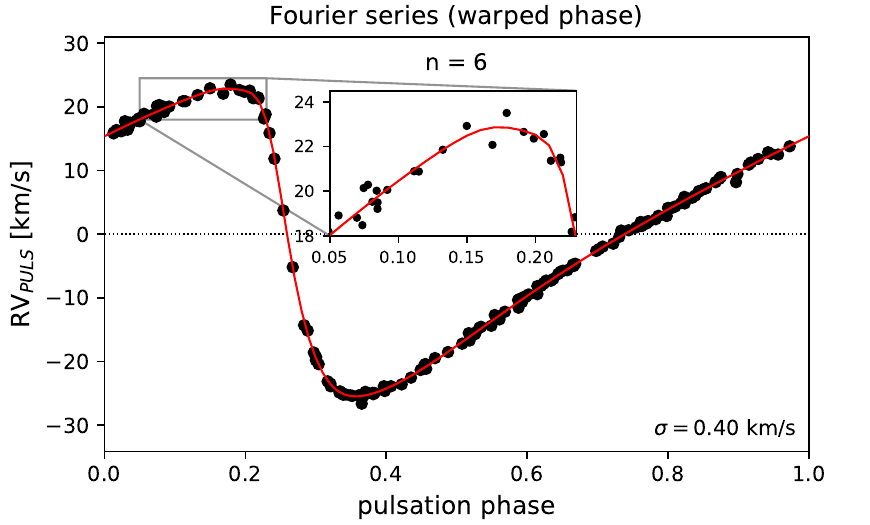}
  \includegraphics[width=0.49\linewidth]{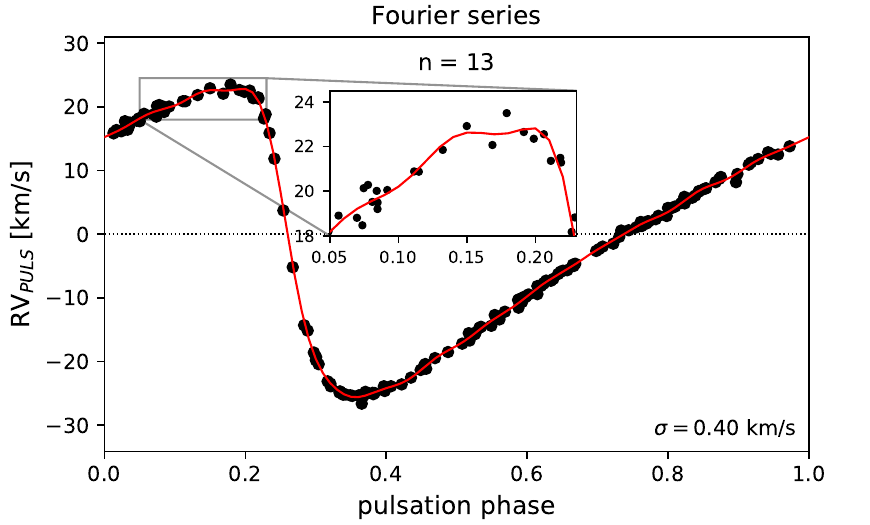}\\
  \includegraphics[width=0.245\linewidth]{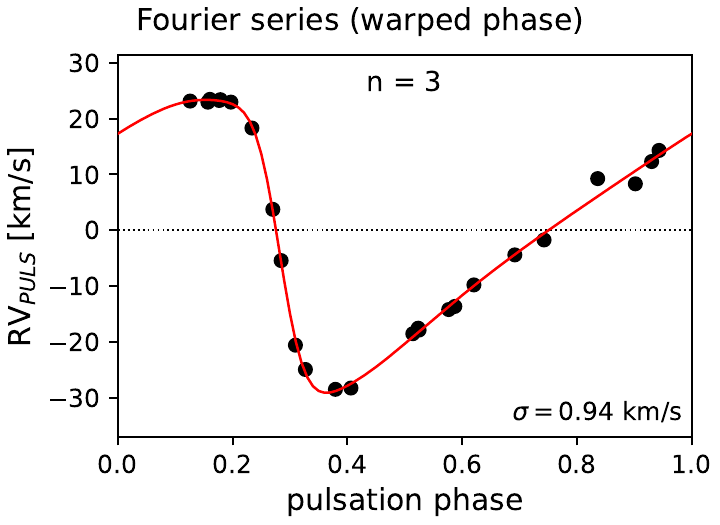}
  \includegraphics[width=0.245\linewidth]{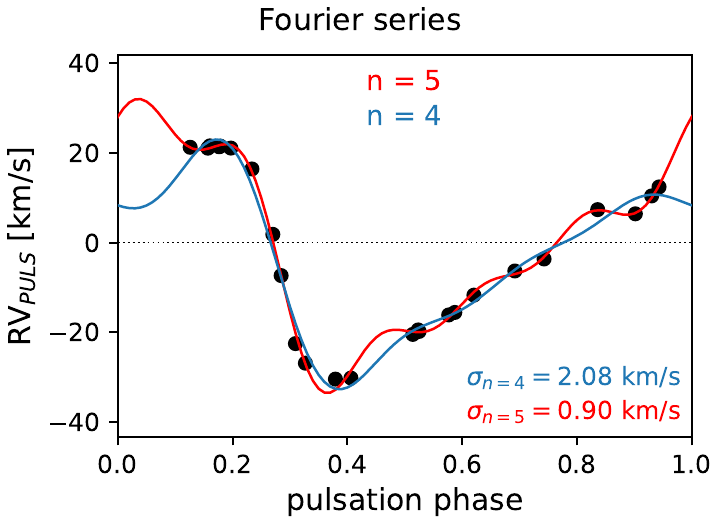}
  \includegraphics[width=0.245\linewidth]{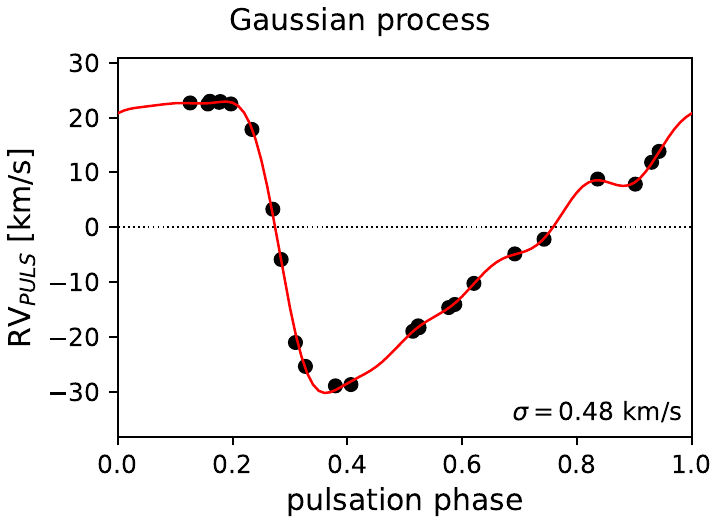}
  \includegraphics[width=0.245\linewidth]{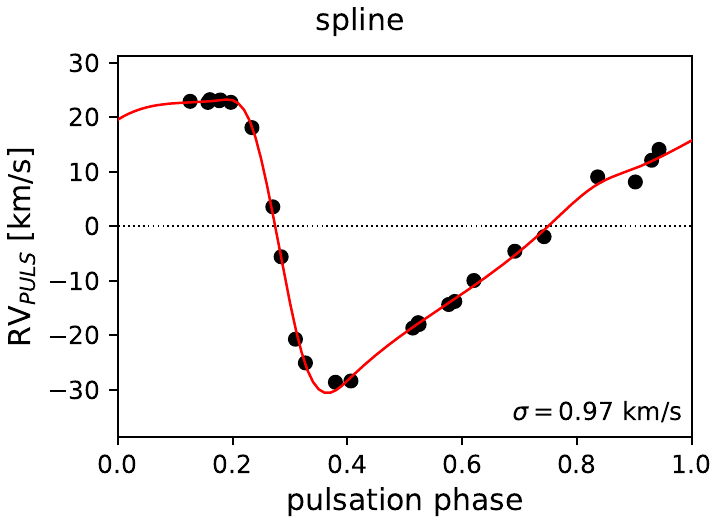}
  \caption{Top panels: Comparison of radial velocity curve fits using a phase-warped sixth-order Fourier series (left) and a standard thirteenth-order Fourier series (right). Both fits yield similar residual standard deviations, but the phase-warped fit is considerably smoother, as shown in the insets.
  Bottom panels: As above but for a smaller number of observations. Fits obtained using a phase-warped third-order Fourier series (1), a standard fifth-order Fourier series (2), Gaussian process regression (3), and B-spline fitting (4). For the latter two methods, the results depend on the adopted model parameters, but obtaining a smooth and accurate representation of the RV curve without overfitting is generally difficult.}
  \label{fig:rv_examples}
\end{figure*}

In the top panels of Fig.~\ref{fig:rv_examples}, we compare phase-warped and standard Fourier series fitting. Both approaches yield similar residual standard deviations, using 13 and 27 Fourier coefficients, respectively. Including the two additional phase-warping parameters, the total number of free parameters is reduced from 27 to 15,
a reduction of approximately 45\%. Moreover, the phase-warped fit is considerably smoother, avoiding the spurious local oscillations present in the standard Fourier fit.

In the bottom panels of Fig.~\ref{fig:rv_examples}, we compare different approaches to fitting an RV curve with sparse phase coverage and relatively few observations. Phase-warped Fourier fitting provides a smooth, accurate representation using only a third-order Fourier series (bottom-left panel). In contrast, standard Fourier fitting requires a compromise between an inadequate representation of the variability ($\sigma = 2.1$~km~s$^{-1}$ for $n=4$) and overfitting ($n=5$; second panel from the left). The two bottom-right panels show two alternative approaches: Gaussian process regression and B-spline fitting. Both yield intermediate results, with the balance between reproducing the variability and avoiding overfitting depending on the adopted model parameters.

\subsection{Light curves}
\label{sec:lcs}

\begin{figure}
  \centering
  \includegraphics[width=0.49\linewidth]{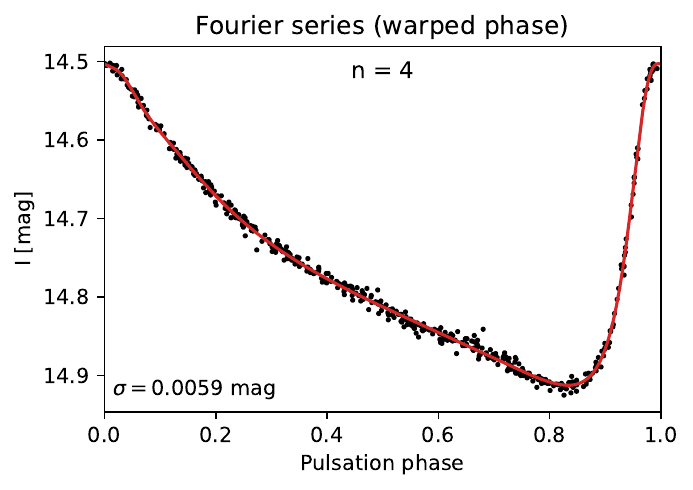}
  \includegraphics[width=0.49\linewidth]{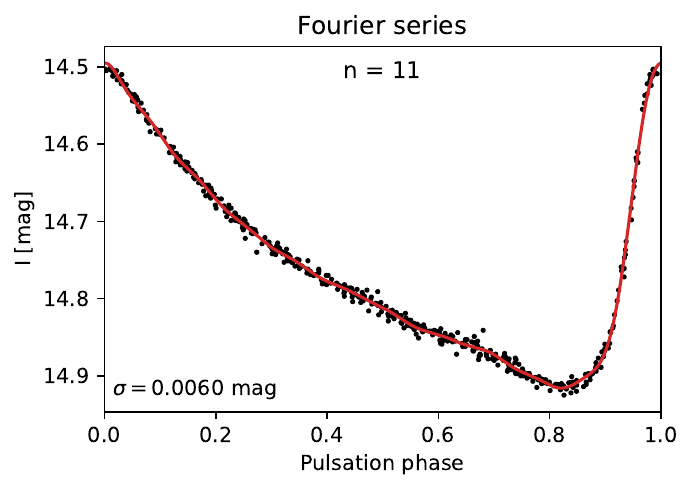}
  \includegraphics[width=0.49\linewidth]{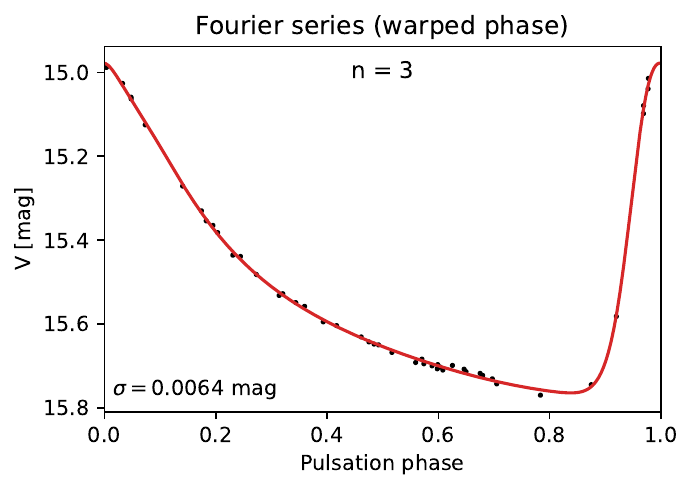}
  \includegraphics[width=0.49\linewidth]{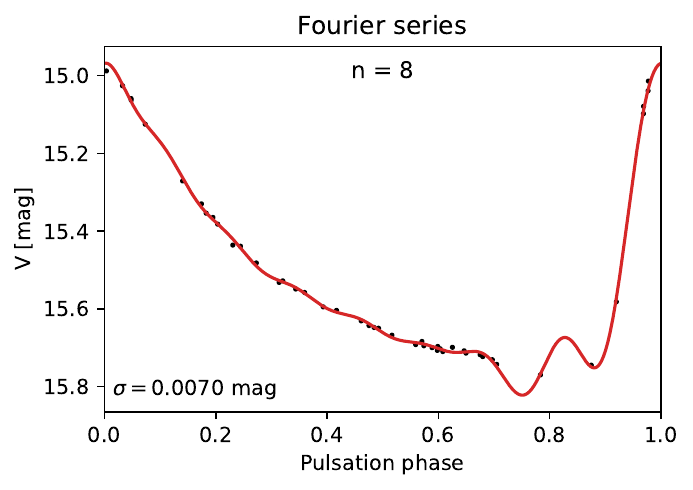}
  \includegraphics[width=0.49\linewidth]{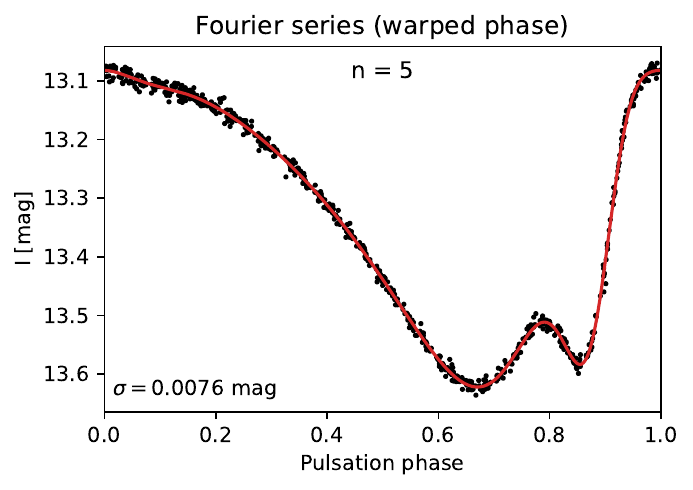}
  \includegraphics[width=0.49\linewidth]{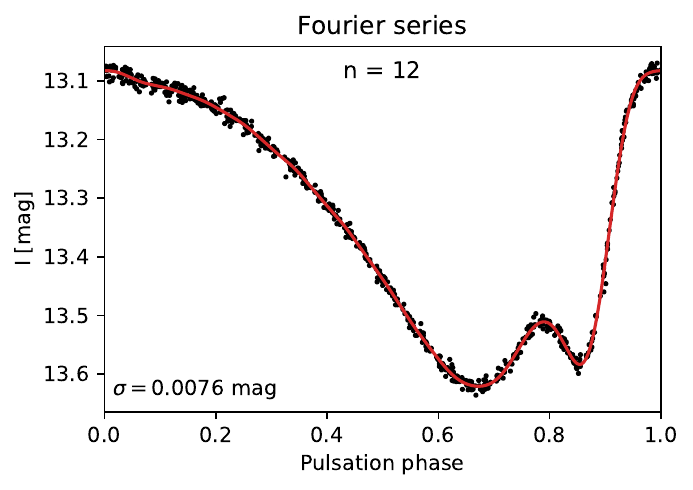}
  \includegraphics[width=0.49\linewidth]{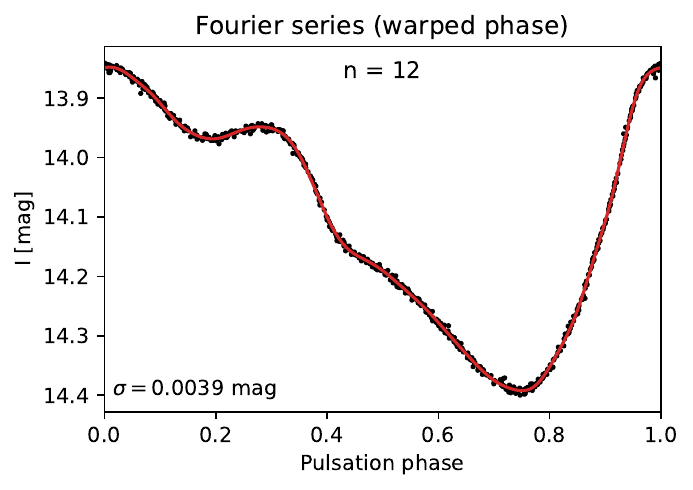}
  \includegraphics[width=0.49\linewidth]{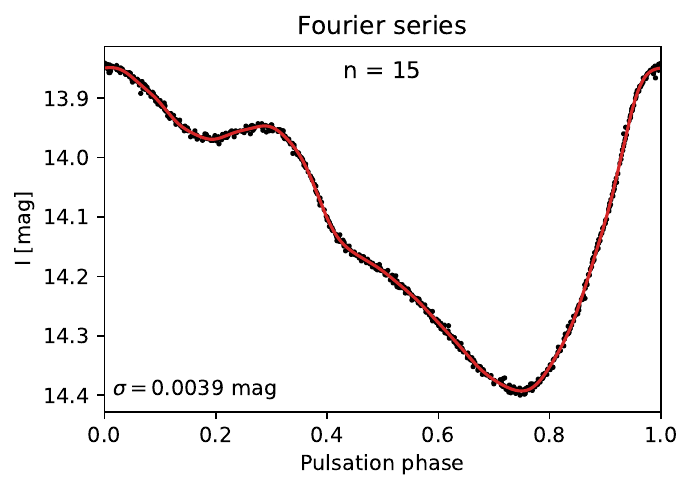}
  \caption{Examples of Fourier series fits to light curves with (left panels) and without (right panels) phase warping. In many cases, the number of free parameters is reduced by more than a factor of two. The improvement is less pronounced for light curves with bumps near the middle of the descending branch (last row), unless the phase warping function is modified (see Appendix~\ref{app:doublewarp}).}
  \label{fig:lc_ex}
\end{figure}

We performed similar tests on 4229 light curves from the OGLE-IV catalog of classical Cepheids \citep{Soszynski_2017AcA_OCVS_MC_Cep}. Selected examples are presented in Fig.~\ref{fig:lc_ex}. The upper two rows show fits to the $I$- and $V$-band
light curves of the same Cepheid, with and without phase warping. The lower two rows illustrate how the improvement changes with the position of the bump in the light curve.
When the bump is close to the ascending branch, its impact on the effectiveness of phase warping is negligible. When it is near the middle of the descending branch,
the warping function described above yields only a modest improvement in the fit. However, modifying the phase-warping function can partially overcome this limitation
(see Appendix~\ref{app:doublewarp}). Fourier series fits with and without phase warping
for the entire analyzed sample of Cepheids are available on Zenodo (see the Data Availability statement).

\begin{figure*}
  \centering
  \includegraphics[width=\linewidth]{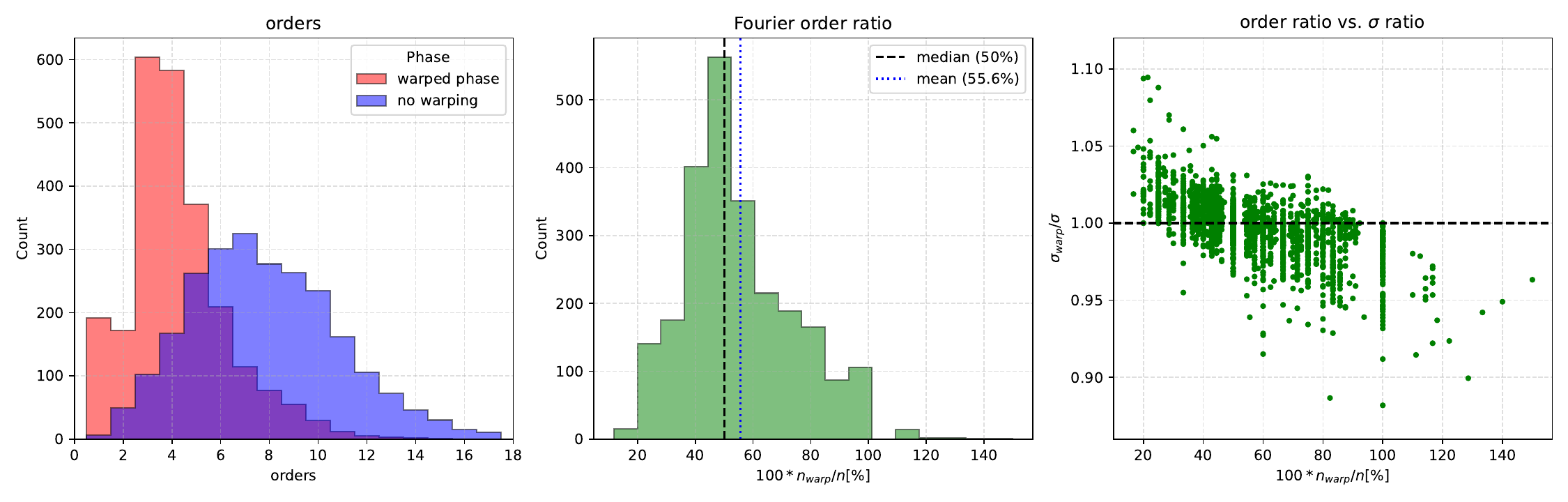}
  \includegraphics[width=0.245\linewidth]{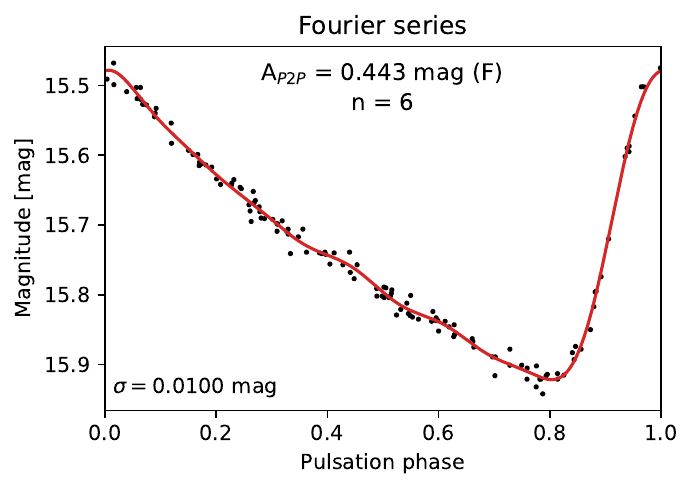}
  \includegraphics[width=0.245\linewidth]{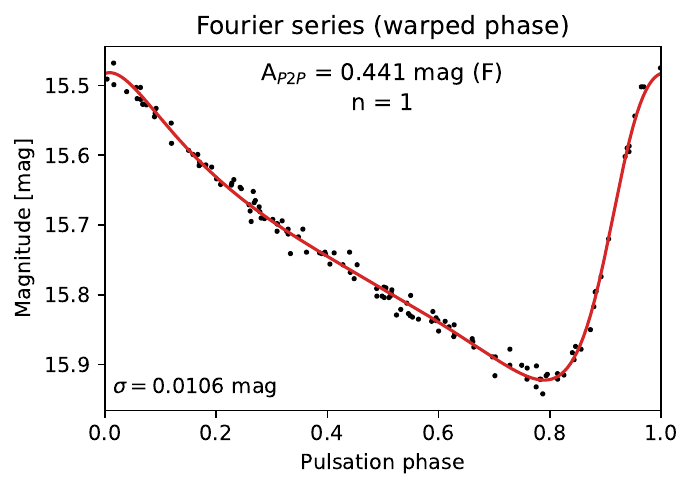}
  \includegraphics[width=0.245\linewidth]{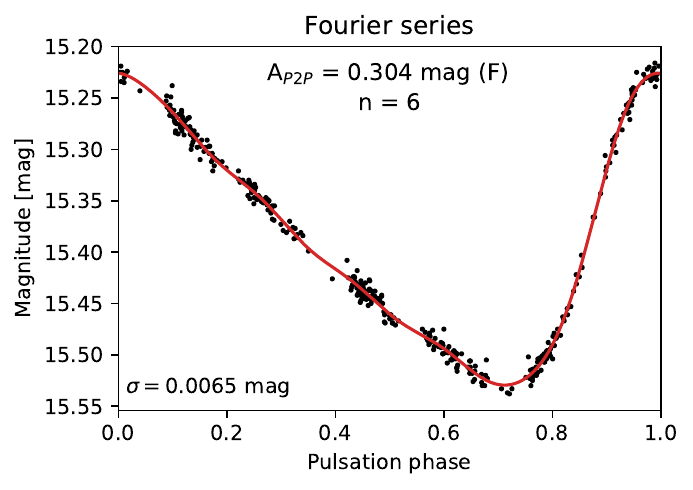}
  \includegraphics[width=0.245\linewidth]{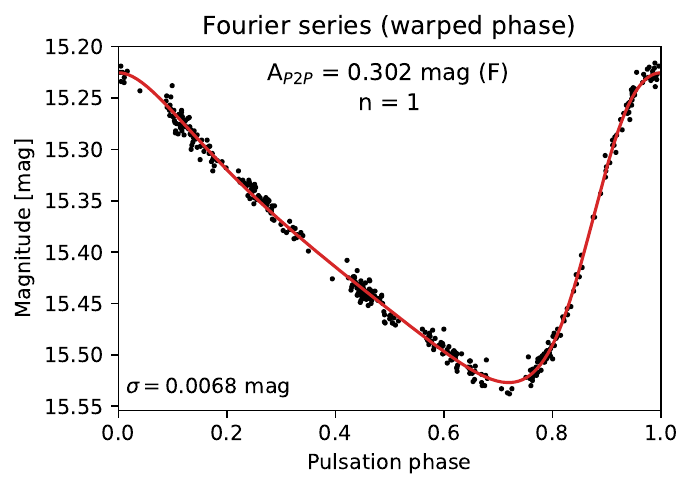}
  \caption{Results for fundamental-mode Cepheids.
  Top: Comparison of the Fourier orders selected with and without phase warping (left), their ratio (middle), and the ratio of the resulting residual standard deviations (right).
  Bottom: Examples of substantial reductions in Fourier order, where sparse sampling or gaps in phase coverage lead to slight overfitting when the BIC selects the Fourier order without phase warping.}
  \label{fig:lc_stats}
\end{figure*}

In the top panels of Fig.~\ref{fig:lc_stats}, we present statistics on the Fourier orders required to represent the light curves of fundamental-mode Cepheids with and without phase warping, as well as the relative reduction in Fourier order ($r_n=100*n_\mathrm{warp}/n$ \%). In both cases, we selected the optimal order using the Bayesian information criterion (BIC; \citealt{Schwarz1978}), yielding a median reduction to 50\% (or to 69\% in the number of parameters). However, since the BIC does not require the fits to have the same residual scatter, we also show the ratio of the residual standard deviations ($r_\sigma = \sigma_\mathrm{warp}/\sigma$) in the rightmost panel. For all light curves for which a similar or slightly higher Fourier order is selected with phase warping, the residual scatter is lower than for standard Fourier fitting. Moreover, for all $r_n>50$\%, $r_\sigma$ is on average lower than 1. Therefore, the effective improvement is better than indicated above, reaching 50\% in the number of parameters as can be seen in the first 3 rows of Fig.~\ref{fig:lc_ex} and in Fig.~\ref{fig:rv_examples}, where we manually matched $\sigma_\mathrm{warp}$ with $\sigma$ as much as possible.

Conversely, for light curves with the largest reductions in Fourier order ($r_n < 50$ \%), standard Fourier fitting employs a large number of harmonics, leading to slight overfitting. This may occur when sparse sampling or gaps in phase coverage lead the BIC to favor models that slightly overfit the data over those that inadequately represent the variability (see the bottom panels of Fig.~\ref{fig:lc_stats}). Effectively, values of $r_\sigma > 1$ mean that standard Fourier series fitting fails to represent a given light curve, while the one that employs phase warping does it using much fewer harmonics (e.g. one instead of six).

For first-overtone Cepheids, the median Fourier order ratio obtained using the BIC is also $r_n=50\%$. In practice, however, a first-order Fourier series is sufficient in most cases, further reducing the median order ratio to $r_n=33\%$. The corresponding statistics are presented in Appendix~\ref{app:extras}. For second-overtone Cepheids, phase warping is unnecessary, as a single harmonic is sufficient even without phase warping for all but one light curve in our sample. This may change for photometric data of substantially higher precision than that of OGLE.

\begin{figure*}
  \centering
  \includegraphics[width=0.8\linewidth]{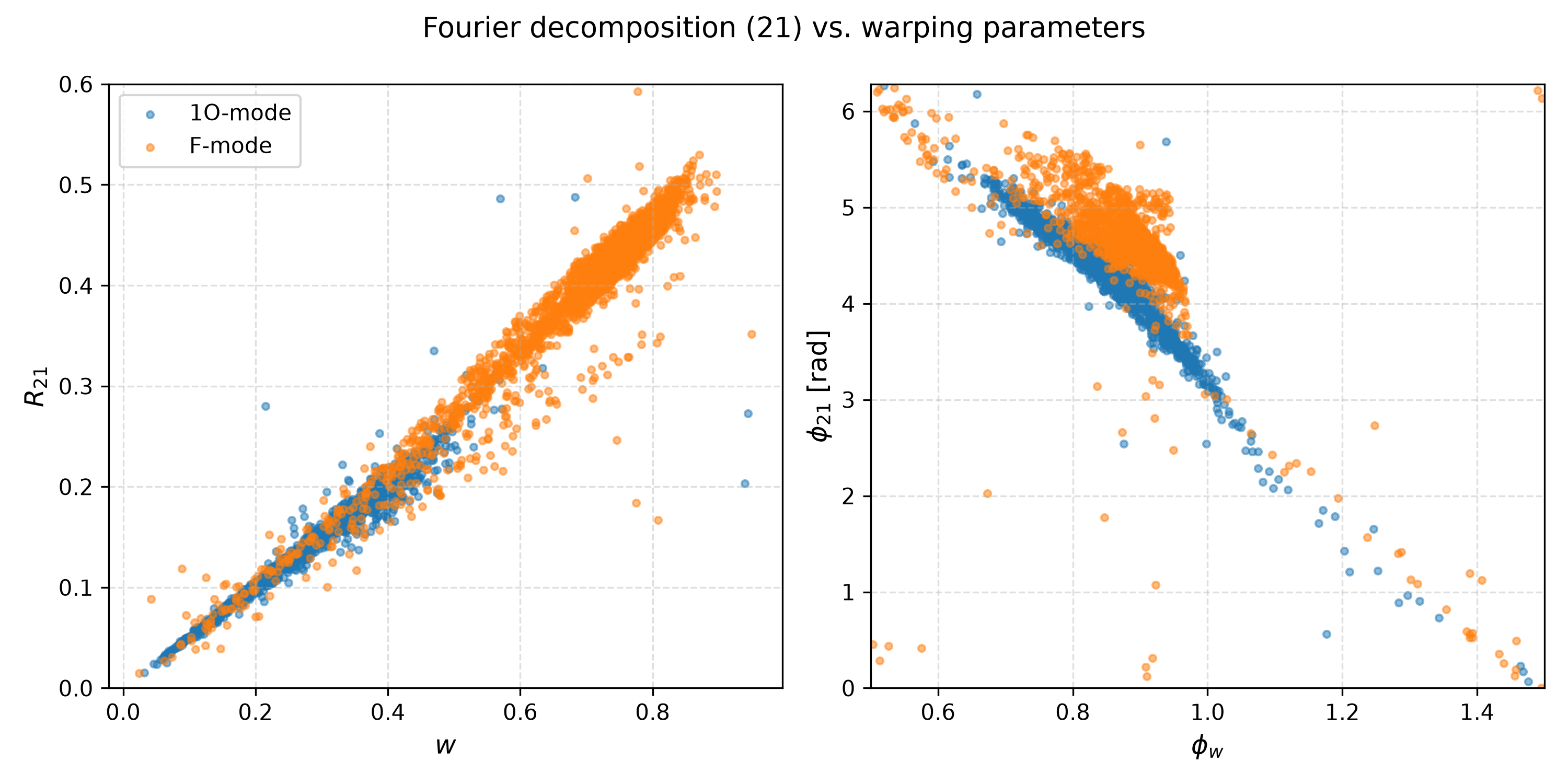}
  \caption{Comparison of phase-warping and Fourier decomposition parameters. Left: Warping strength $w$ versus Fourier amplitude ratio $R_{21}$. Right: Reference warping phase $\phi_w$ versus Fourier phase difference $\phi_{21}$.}
  \label{fig:param_comp}
\end{figure*}

Interestingly, when the phase-warping parameters are determined from a first-order Fourier series fit (approach~3), strong correlations emerge between these parameters and the Fourier amplitude ratios and phase differences, particularly between $w$ and $R_{21}$ (see Fig.~\ref{fig:param_comp}). However, the substantial suppression of higher-order harmonics ($n>1$), illustrated in the bottom panel of Fig.~\ref{fig:warp_ex}, suggests that $w$ is not merely an alternative representation of $R_{21}$ but encodes information contained in several higher-order Fourier terms. The adopted warping function thus captures most of the complexity of pulsational variability, allowing curves without resonance-induced bumps to be approximated remarkably well by a simple sinusoid (see Appendix~\ref{app:n1} for examples).

\section{Conclusions}

We have shown that phase warping provides a compact and smooth representation of pulsational variability, reducing the number of fitting parameters by approximately 50\% without requiring training samples or predefined templates. The method applies to different classes of pulsating variables across a wide range of periods and observational quantities, offering a promising framework for analyzing sparsely sampled data relevant to stellar pulsation studies and the cosmic distance scale.

We expect the method to be particularly beneficial for the reconstruction of RV and light curves for applications of the Baade--Wesselink technique and related studies, where sparse phase coverage may compromise the accuracy of the reconstructed variability and derived distances. Examples of studies that could benefit from phase warping include \citet{Gieren_2018_PL_FeH, Bras2024, Wielgorski2024, Hocde2026, Wielgorski2026}. A compact representation of pulsational variability may also facilitate the disentangling of orbital and pulsational motion in binary Cepheids \citep[e.g.,][]{cep1347_ApJL_2022, Pilecki_2024_cepgiants2, Shetye2024}.

Similarly, phase warping can facilitate the construction of purely data-driven PL (Leavitt) and PLZ relations when only a limited number of observations is available. This is particularly relevant for studies based on sparsely sampled near- and mid-infrared photometry of different classes of pulsating stars \citep[e.g.,][]{Chown2021, Wielgorski2022, Ripepi2022, Zgirski2023, Sicignano2024, Bras2025, Wielgorski2026}, as well as for the analysis of photometric and RV time series obtained with \textit{Gaia} \citep[e.g.,][]{Ripepi2023, Clementini2023, Bhuyan2024}. The method may also prove particularly useful for studies of extragalactic Cepheids based on multi-epoch
\textit{HST} observations \citep[e.g.,][]{Javanmardi2021, Riess_2022_Hubble_1.4,
Yuan2022} and future \textit{JWST} observations with sufficient phase coverage. For applications where phase coverage is insufficient for independent fitting, the method can also facilitate the construction of smooth and compactly parametrized light and RV curve templates.

Finally, phase warping reveals a remarkable analogy between pulsational variability and Keplerian orbital motion in binary systems, with the warping strength $w$ being the mathematical analog of orbital eccentricity. The efficiency with which the same transformation between orbital anomalies simplifies the representation of pulsational variability may also provide new insights into the underlying physics of stellar pulsation.


\begin{acknowledgments}
The research leading to these results received funding from the Polish National Science Center grant SONATA BIS 2020/38/E/ST9/00486. The work was co-funded by the European Union (project No. 101183150 - OCEANS).
This research used NASA's Astrophysics Data System Service.
\end{acknowledgments}

\section*{Data Availability}

Additional results of the light-curve analysis, including the phase-warping and Fourier decomposition parameters and the corresponding light-curve fits for the analyzed sample of classical Cepheids, are available on Zenodo at \dataset[doi:10.5281/zenodo.24748628]
{https://doi.org/10.5281/zenodo.24748628}.


\appendix

\section{Phase warping with a first-order Fourier series}
\label{app:n1}

As discussed in the main text, phase warping substantially reduces the complexity of pulsational variability, allowing its overall shape to be accurately represented by a single harmonic. Here we present light-curve fits obtained directly from the first step of approach~3 (Section~\ref{sec:method}), in which a first-order Fourier series is fitted simultaneously with the warping parameters. The fitted model thus takes
the form:

\begin{equation}
A_0 + A_1 \cos\left(\varphi(\phi; w,\phi_w)
+ \varphi_1\right).
\end{equation}

\begin{figure*}
  \centering
  \includegraphics[width=0.32\linewidth]{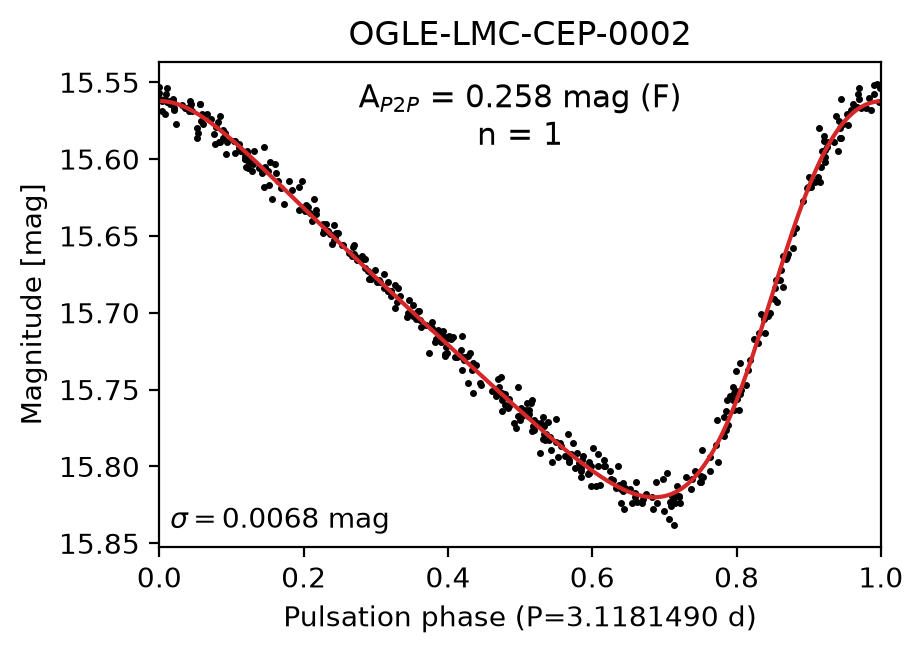}
  \includegraphics[width=0.32\linewidth]{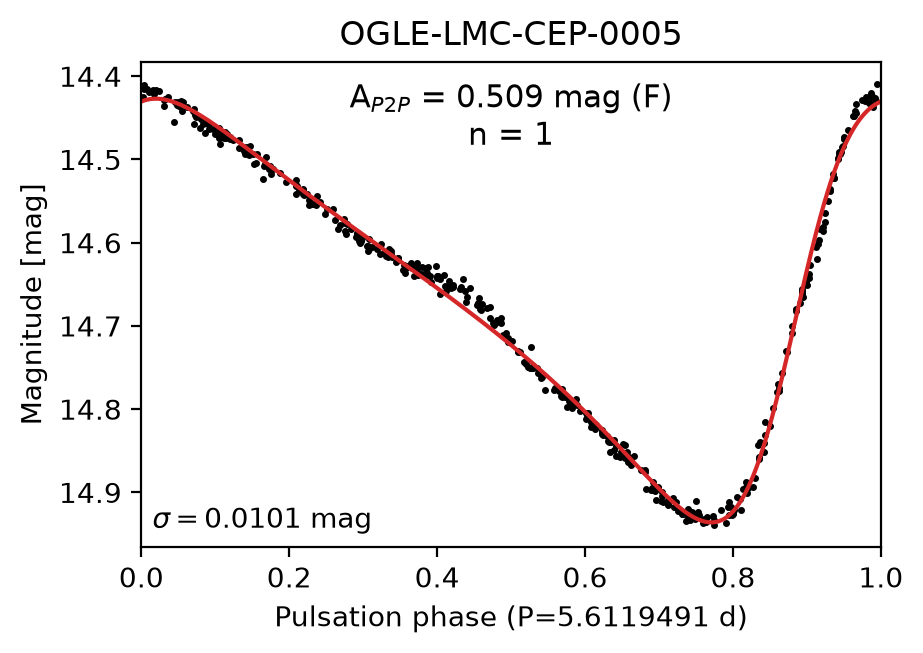}
  \includegraphics[width=0.32\linewidth]{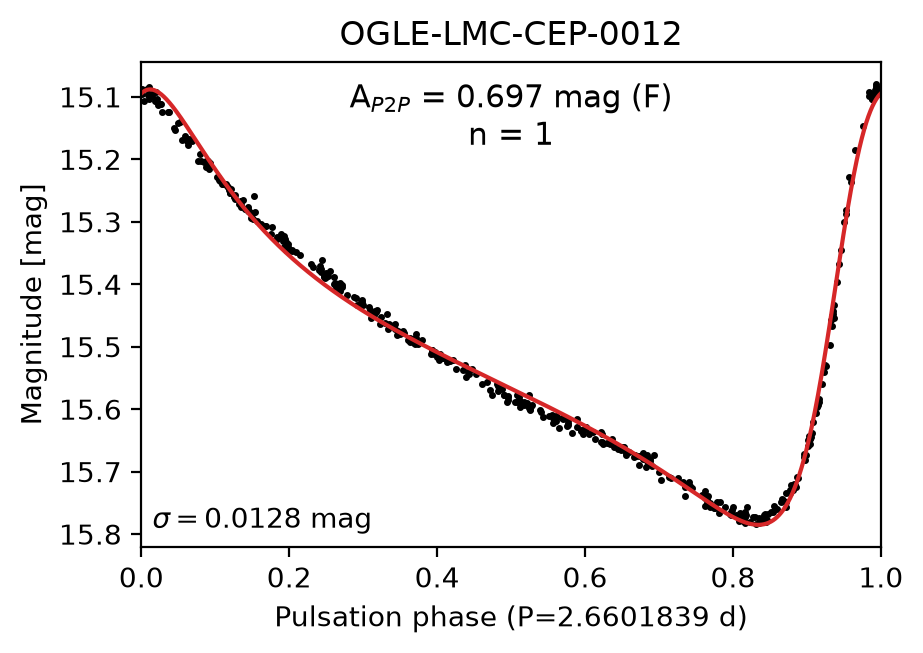}
  \includegraphics[width=0.32\linewidth]{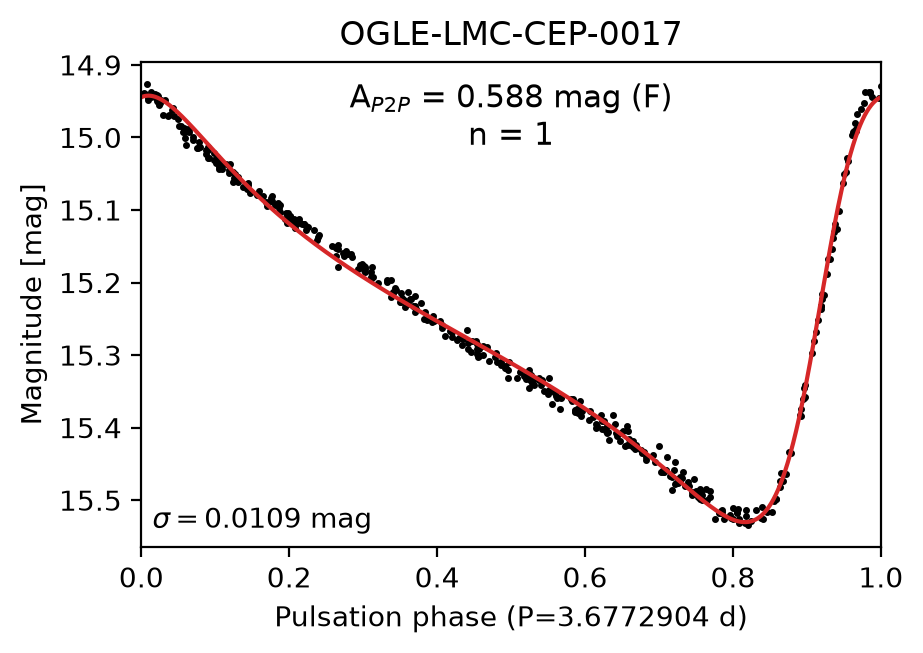}
  \includegraphics[width=0.32\linewidth]{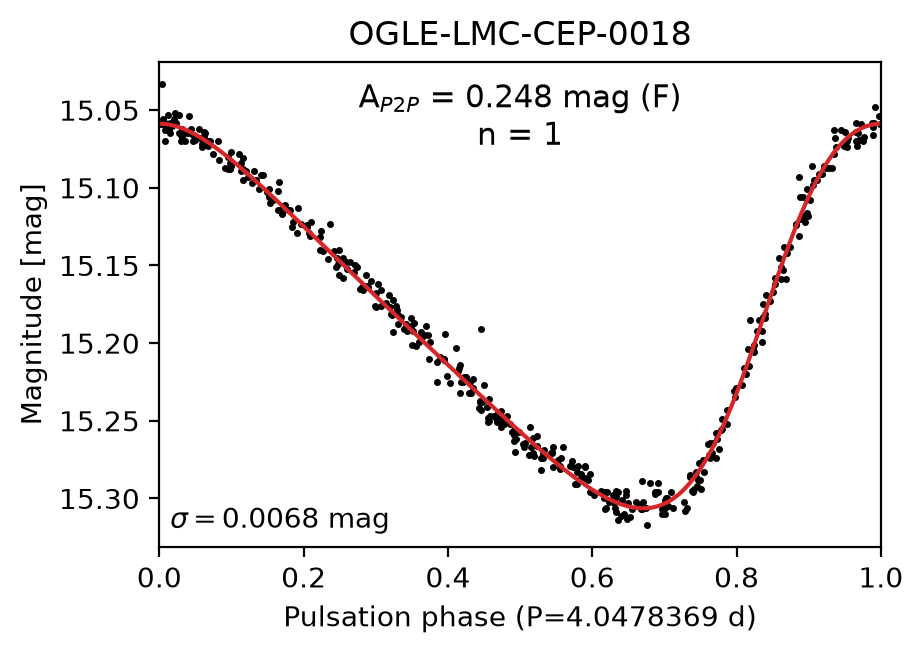}
  \includegraphics[width=0.32\linewidth]{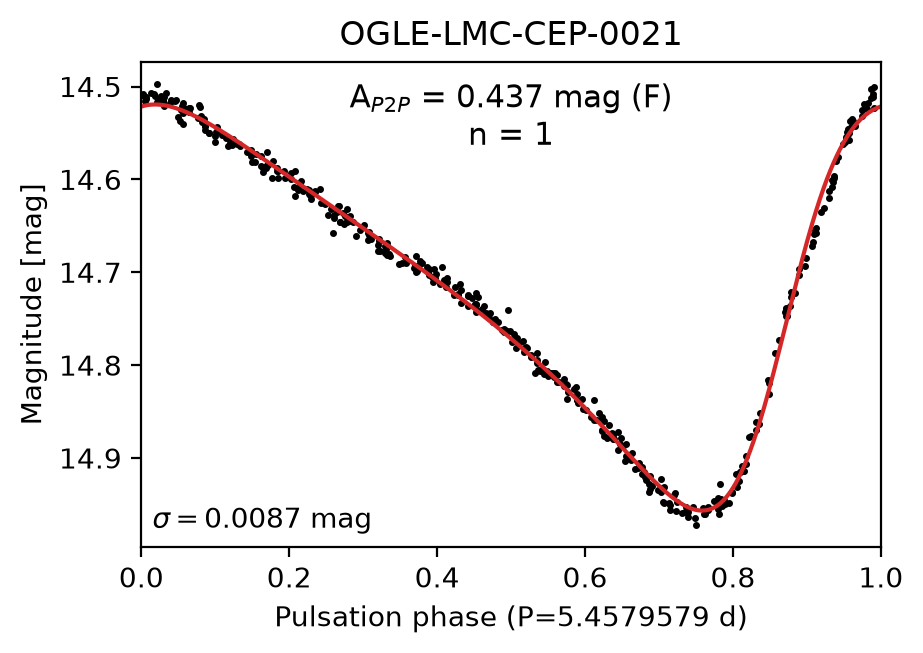}
  \includegraphics[width=0.32\linewidth]{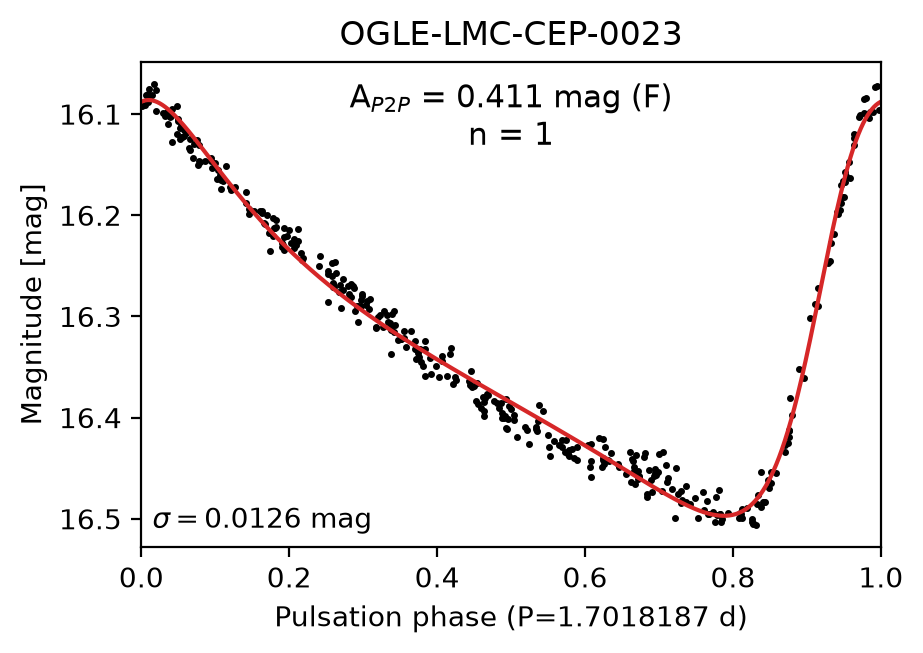}
  \includegraphics[width=0.32\linewidth]{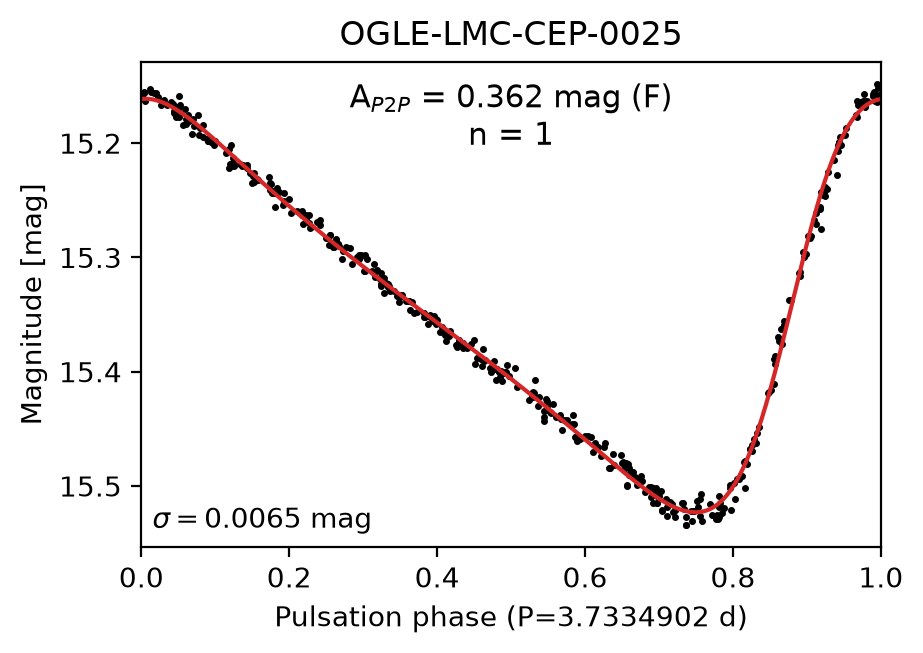}
  \includegraphics[width=0.32\linewidth]{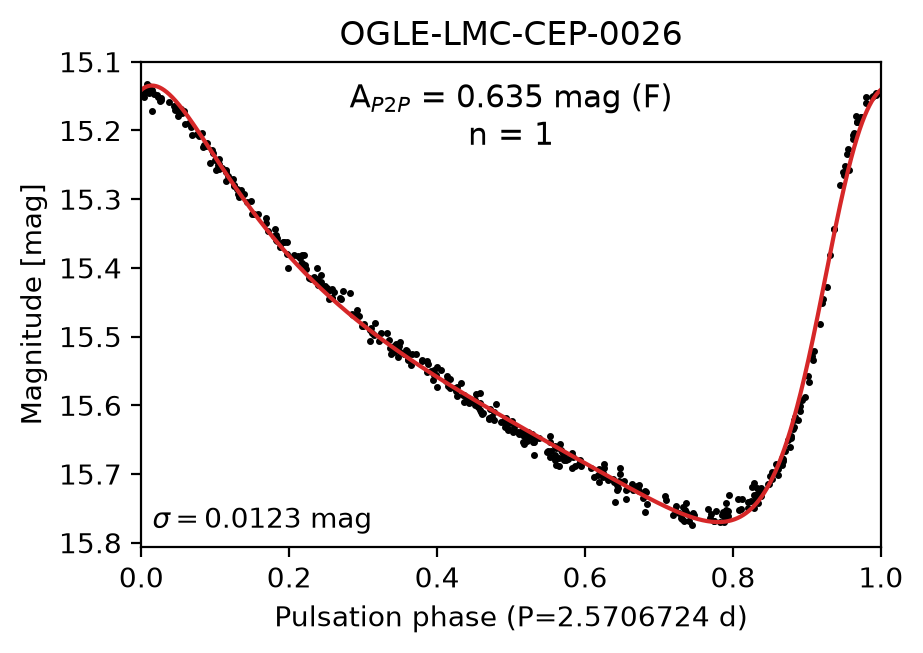}
  \includegraphics[width=0.32\linewidth]{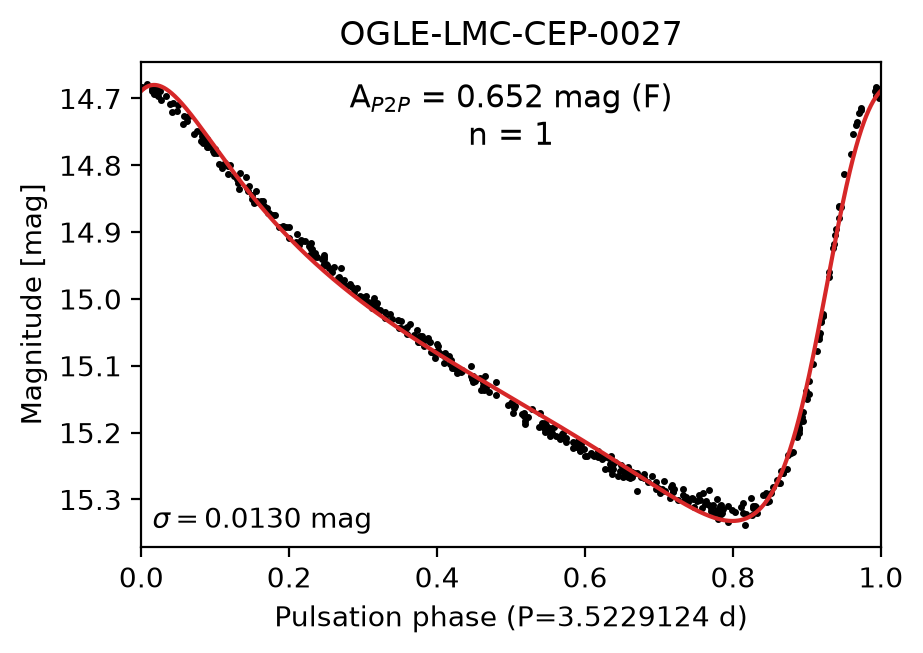}
  \includegraphics[width=0.32\linewidth]{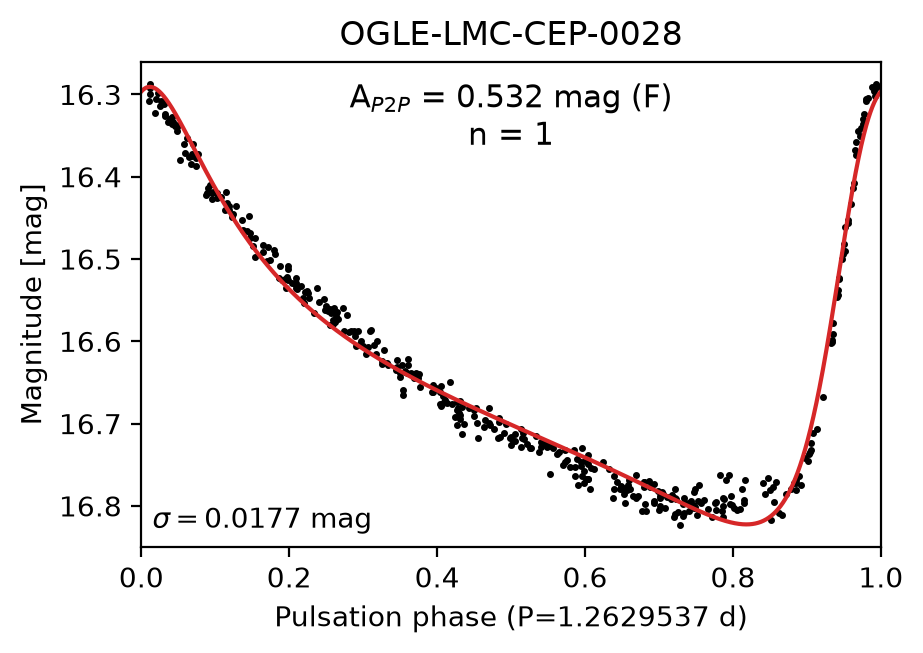}
  \includegraphics[width=0.32\linewidth]{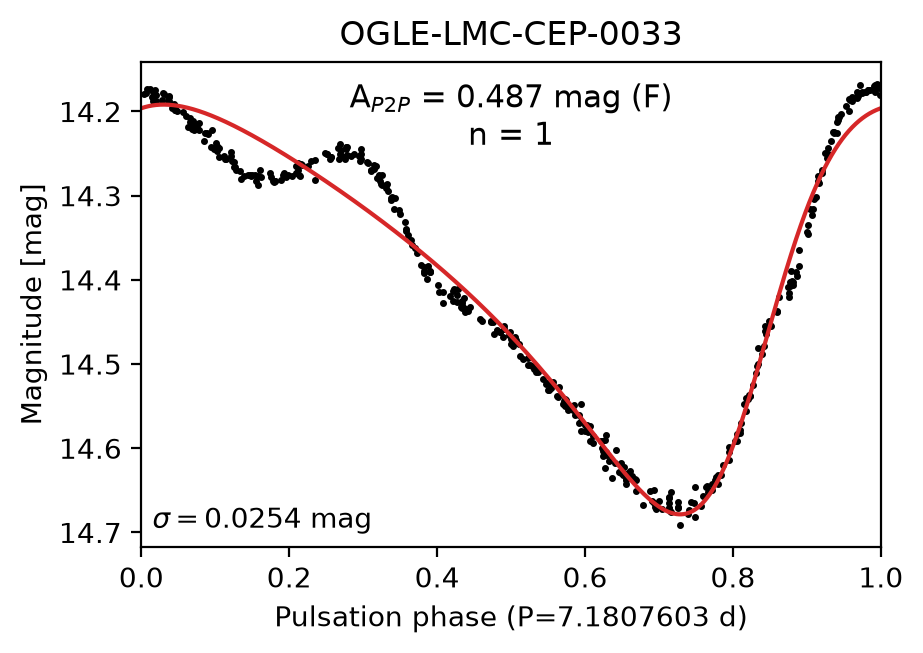}
  \caption{Example of performance of warped-phase Fourier fitting using only one harmonic for first twelve fundamental-mode Cepheids from the OGLE-IV catalog. In most cases the model is sufficient to describe the variability. Larger deviations are present only for bump Cepheids.}
  \label{fig:lc_n1ex}
\end{figure*}

Figure~\ref{fig:lc_n1ex} shows the resulting light-curve fits for 12 fundamental-mode Cepheids from the OGLE catalog. Despite its simplicity, the model reproduces the variability remarkably well in most cases. A notable exception is the bump in the light curve shown in the bottom right panel, although even in this case the overall shape is well recovered.
The corresponding first-order phase-warped light-curve fits for the entire analyzed sample of Cepheids are available on Zenodo (see the Data Availability statement).

\section{Adjusting the phase-warping function: a double-warping example}
\label{app:doublewarp}

The proposed warping function works well for most classical Cepheids. An exception occurs when a bump is located near the middle of the descending branch, or, more precisely, approximately half a pulsation cycle before the steep ascending branch. In such cases, the original warping function compresses the descending branch in phase, increasing the Fourier order required to reproduce the bump. However, the phase-warping method is not restricted to a specific functional form, and the warping function can be adjusted to better accommodate different variability shapes.

\begin{figure}
  \centering
  \includegraphics[width=0.49\linewidth]{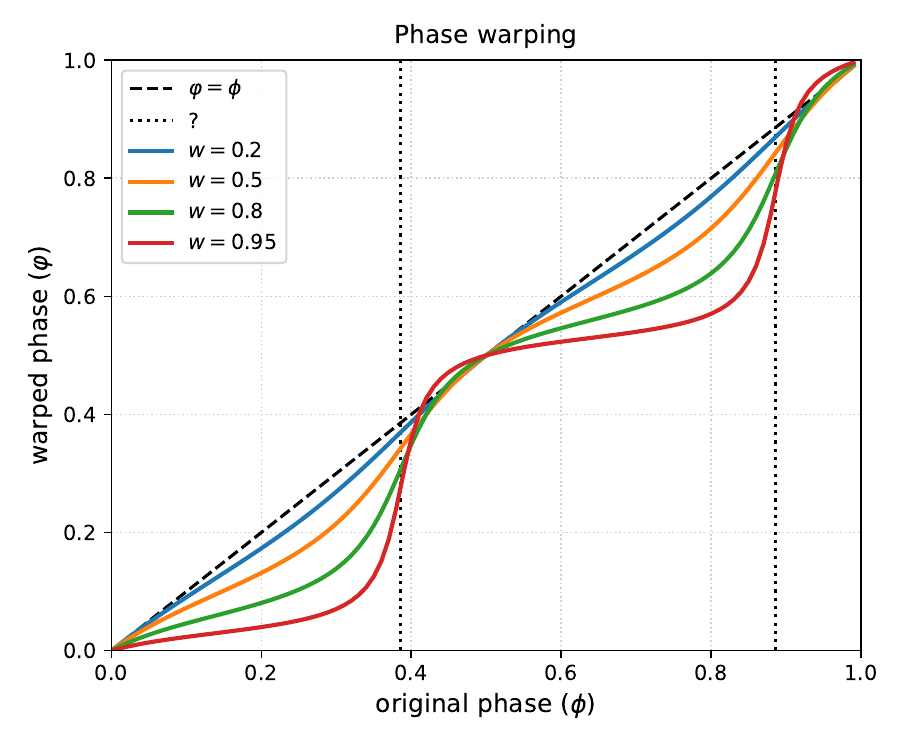}
  \includegraphics[width=0.49\linewidth]{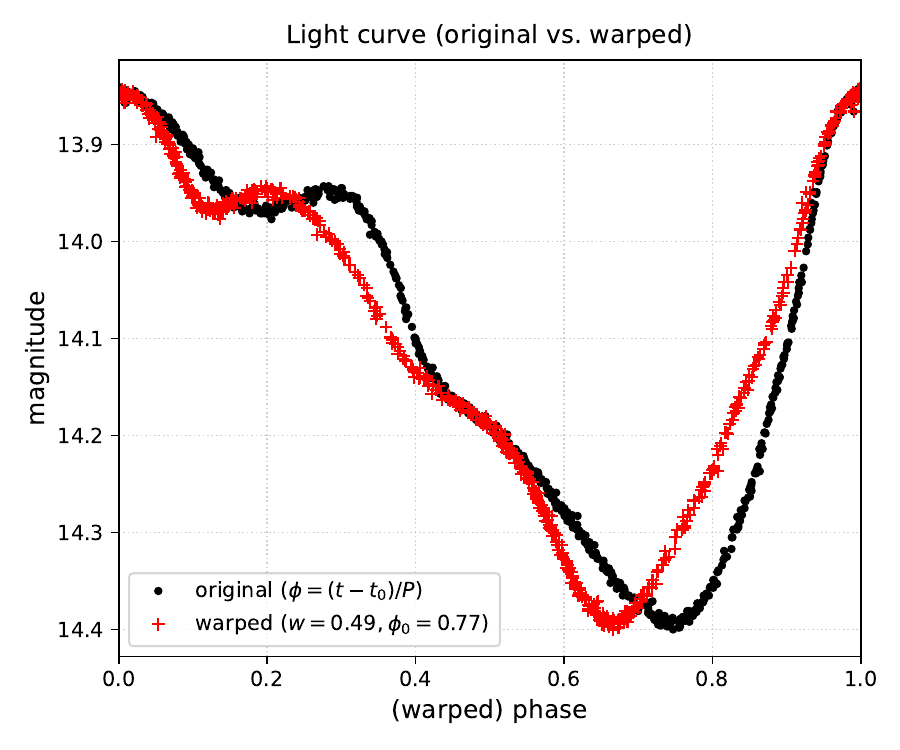}
  \includegraphics[width=0.49\linewidth]{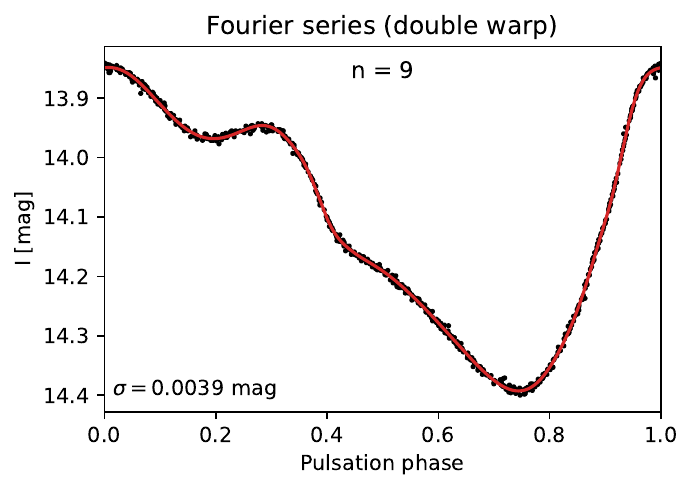}
  \caption{Top: Double-warped phase as a function of the original phase for several values of the warping strength $w$ (left), and an example light curve in the original and double-warped phase domains (right). Bottom: The same light curve as in the bottom panels of Fig.~\ref{fig:lc_ex}, but fitted in the double-warped phase domain.}
  \label{fig:doublewarp}
\end{figure}

Here we explore a double-warping function illustrated in Fig.~\ref{fig:doublewarp}. It requires no additional free parameters and consists of two consecutive applications of the original warping function. The resulting light curve (top right panel) exhibits
a better balance between the steepness of the bump and that of the ascending branch. With this modified function, a ninth-order Fourier series achieves a representation of the variability comparable to those obtained with 15 harmonics without phase warping or 12 harmonics with the original warping function (see Fig.~\ref{fig:lc_ex}).

Further modifications, such as introducing a third warping parameter controlling the relative strengths of the two components, could further reduce the required Fourier order at the cost of one additional free parameter.

\section{Phase warping and Fourier decomposition parameters and statistics}
\label{app:extras}

\begin{figure}
  \centering
  \includegraphics[width=\linewidth]{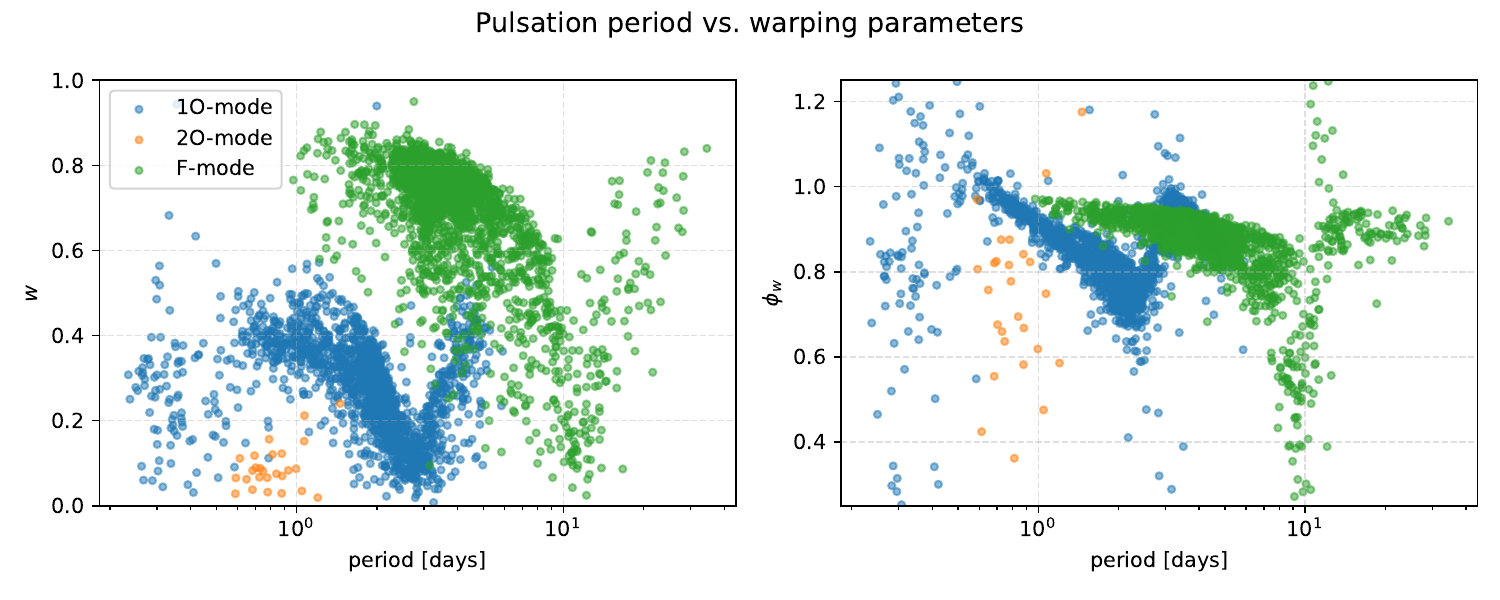}
  \includegraphics[width=\linewidth]{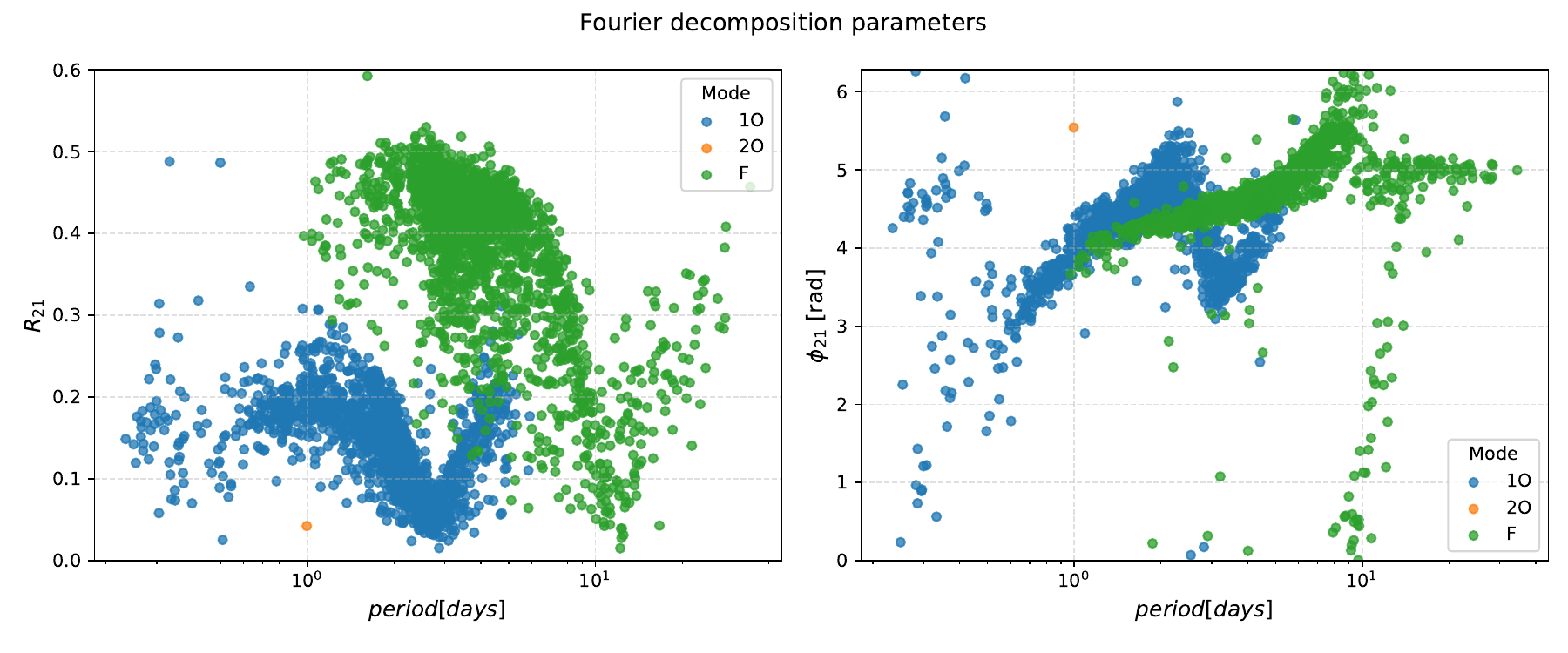}
  \caption{Dependence of phase-warping parameters (top) and Fourier decomposition parameters (bottom) on the pulsation period and mode of classical Cepheids. Note that $R_{21}$ is defined only for one 2O Cepheid, while $w$ is defined for all of them. The overlapping for $\phi_{21}$ is also higher than for $\phi_w$.}
  \label{fig:period_pars}
\end{figure}

In the top panels of Fig.~\ref{fig:period_pars}, we show the dependence of the warping strength and reference warping phase on the pulsation period and mode of
classical Cepheids. For the vast majority of Cepheids, the warping parameters follow well-defined sequences with visibly less scatter than the commonly used Fourier decomposition parameters (bottom panels). Moreover, the sequences for different pulsation modes exhibit less overlap, and the warping parameters can be determined even for second-overtone Cepheids, potentially facilitating pulsation mode classification using only two parameters. Given the usefulness of Fourier decomposition parameters in studies of pulsation modes and resonances \citep[e.g.,][]{Hocde2024}, the warping parameters may provide complementary
diagnostics of stellar pulsation properties.

The well-defined period dependence of the warping parameters also allows them to be fixed at values expected for a given type of variable, pulsation mode,
period, and reference epoch, or to be used as initial values in the fitting procedure. For example, for a typical fundamental-mode Cepheid with a pulsation
period of 2--5 days, adopting $w=0.75$ and $\phi_w=0.93$ should substantially reduce the number of harmonics required to represent its variability.

\begin{figure*}
  \centering
  \includegraphics[width=\linewidth]{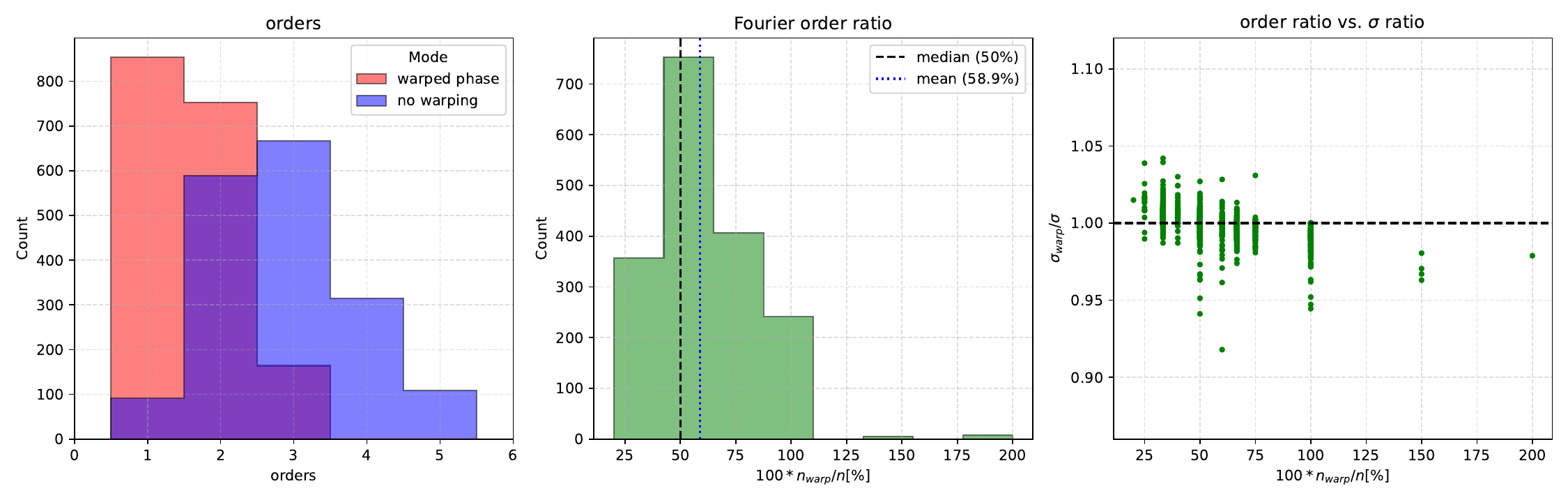}
  \includegraphics[width=0.245\linewidth]{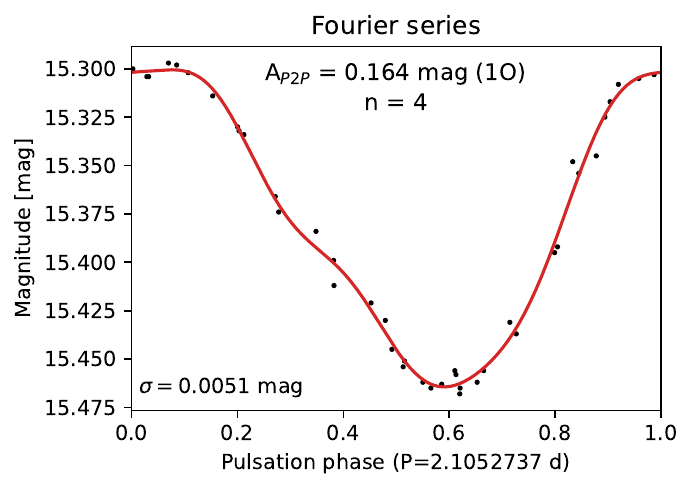}
  \includegraphics[width=0.245\linewidth]{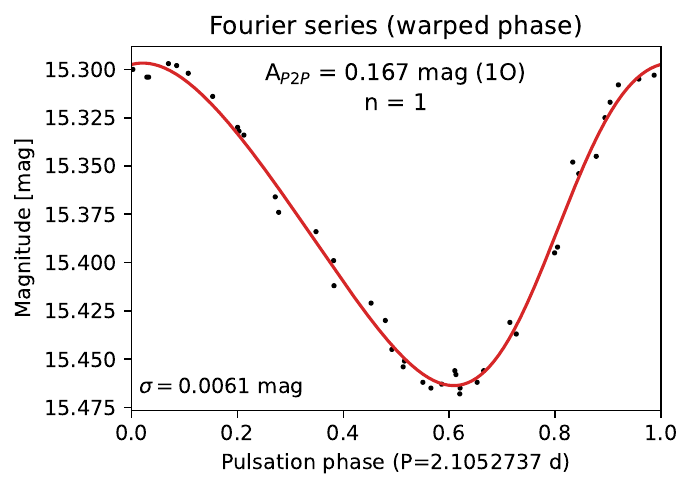}
  \includegraphics[width=0.245\linewidth]{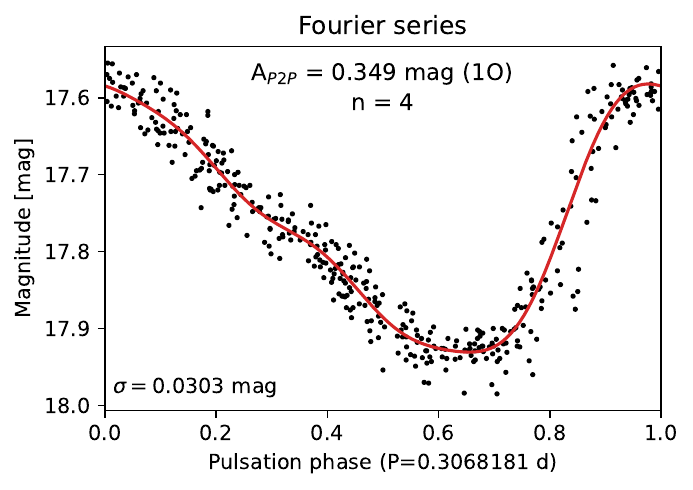}
  \includegraphics[width=0.245\linewidth]{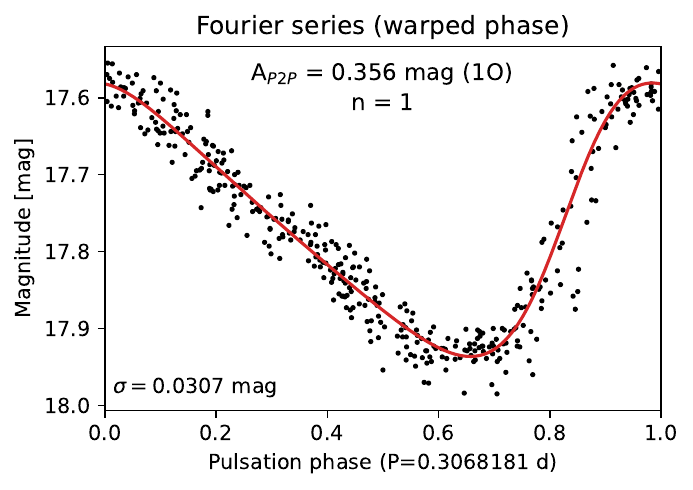}
   \caption{Results for first-overtone Cepheids.
   Top: Comparison of the Fourier orders selected with and without phase warping (left), their ratio (middle), and the ratio of the resulting residual standard deviations (right).
   Bottom: Examples of substantial reductions in Fourier order, illustrating how sparse or noisy data may lead to overfitting when the Fourier order is selected using the BIC without phase warping.}
  \label{fig:lcstats_1O}
\end{figure*}

In Fig.~\ref{fig:lcstats_1O}, we present the same Fourier order statistics as in Fig.~\ref{fig:lc_stats}, but for first-overtone Cepheids. The results are similar: when the same or a larger number of harmonics is used with phase warping, the residual scatter is lower. For larger reductions in Fourier order, the differences in residual scatter are small, with standard Fourier
fits yielding slightly lower residual standard deviations at the cost of substantially more harmonics. This may lead to overfitting when the data are noisy or only a limited number of observations is available, as illustrated in the bottom panels.

\begin{figure*}
  \centering
  \includegraphics[width=0.9\linewidth]{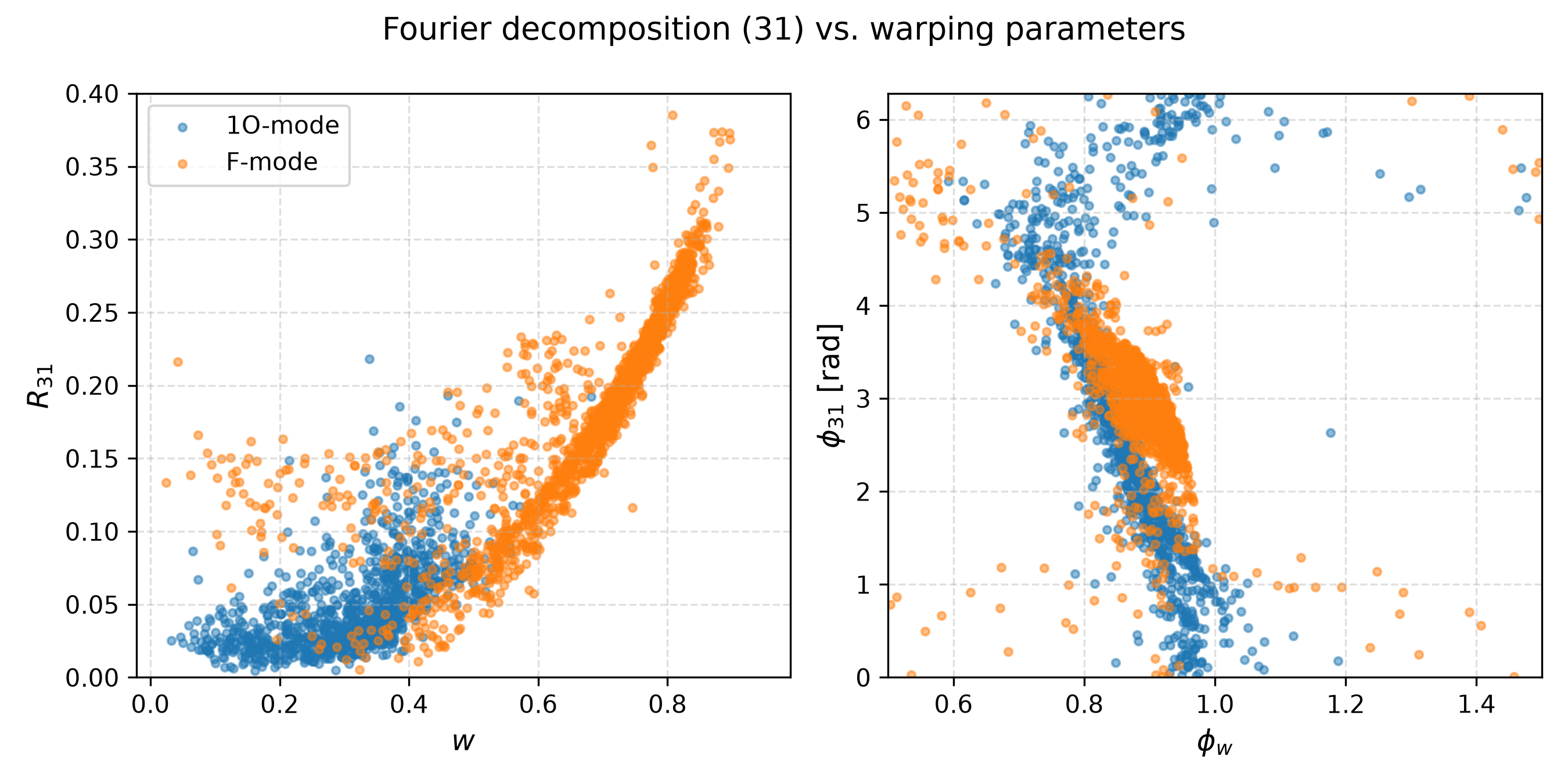}
  \caption{Comparison of phase-warping and Fourier decomposition parameters. Left: Warping strength $w$ versus Fourier amplitude ratio $R_{31}$.
  Right: Reference warping phase $\phi_w$ versus Fourier phase difference $\phi_{31}$.}
  \label{fig:param_comp_31}
\end{figure*}

In Fig.~\ref{fig:param_comp_31}, we compare the phase-warping parameters with two additional Fourier decomposition parameters, $R_{31}$ and $\phi_{31}$. Although weaker than those found for $R_{21}$ and $\phi_{21}$ (Fig.~\ref{fig:param_comp}), the correlations remain significant, further supporting our conclusion in Section~\ref{sec:method} that phase warping captures information contained in higher-order Fourier harmonics.

\begin{figure}
  \centering
  \includegraphics[width=0.8\linewidth]{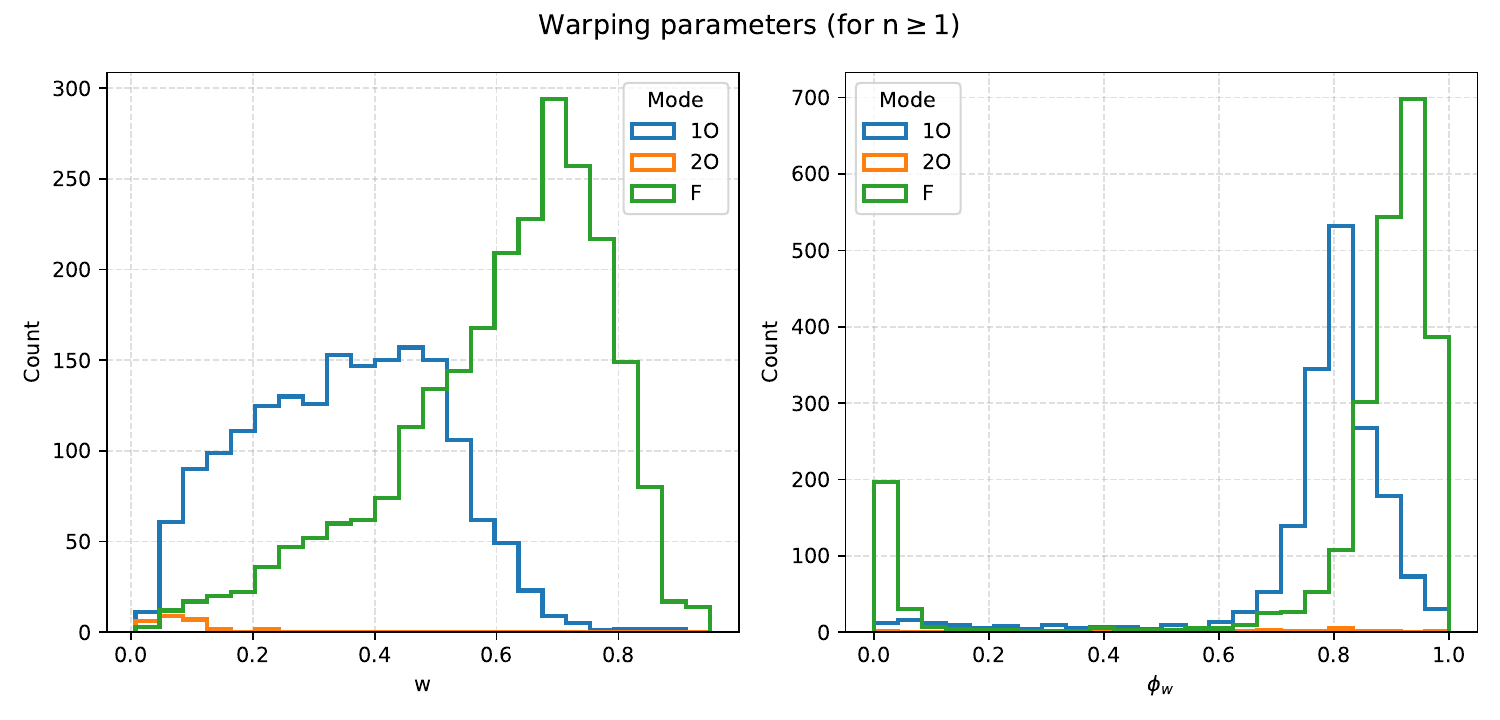}
  \includegraphics[width=0.8\linewidth]{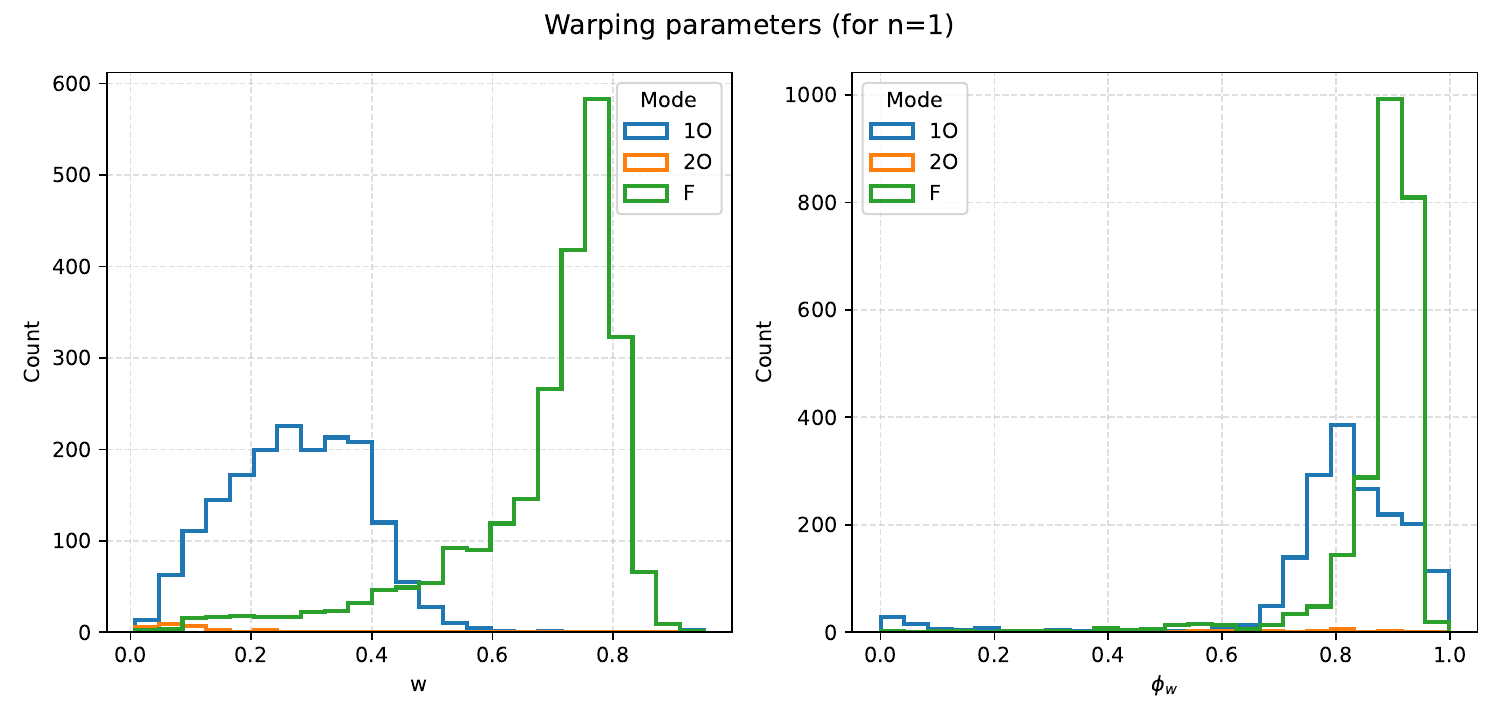}
  \caption{Distributions of phase-warping parameters for classical Cepheids pulsating in the fundamental (F), first-overtone (1O), and second-overtone (2O) modes. Top: Parameters obtained using approach~2, with $n$th-order Fourier series fitted simultaneously with the warping parameters.
  Bottom: Parameters obtained from the first step of approach~3, using phase-warped first-order Fourier series.}
  \label{fig:warp_pars}
\end{figure}

In Fig.~\ref{fig:warp_pars}, we present the distributions of the phase-warping parameters obtained using approaches~2 and~3 described in Section~\ref{sec:method}. The parameter distributions are narrower when a single harmonic is used for all light curves. When the warping parameters are fitted simultaneously with higher-order Fourier series, the distributions of warping strengths extend toward $w=0.5$ for both F and 1O Cepheids. This suggests that approach~3 may yield suboptimal warping parameters for more complex variability shapes. We therefore recommend using either approach~2 or~4 unless a first-order Fourier series is sufficient to represent the variability. However, approach~3 is preferable when the warping parameters themselves are used to characterize light-curve morphology.

\bibliography{pulsfit_letter}{}
\bibliographystyle{aasjournal71}



\end{document}